\pdfoutput=1
\documentclass[11pt]{article}
\usepackage[margin=1in]{geometry}
\usepackage[T1]{fontenc}
\usepackage{lmodern}
\usepackage{amsmath,amssymb}
\usepackage{graphicx}
\usepackage{booktabs}
\usepackage{xcolor}
\usepackage{setspace}
\usepackage[super]{cite}
\usepackage[font=small,labelfont=bf,labelsep=period]{caption}
\usepackage[colorlinks=true,allcolors=blue!50!black]{hyperref}

\newcommand{\Lsq}{L^{\square}_{k}}
\newcommand{\Ltr}{L^{\square}_{k,\mathrm{tr}}}
\newcommand{\Lmw}{L^{\square}_{k,\mathrm{mw}}}
\newcommand{\Rsq}{R^{\square}_{n}}
\newcommand{\etas}{\eta_{s}}
\newcommand{\Tc}{T_{c}}
\newcommand{\Tch}{T_{c,50}}
\newcommand{\Tb}{T_{\mathrm{b}}}
\newcommand{\kB}{k_{B}}
\newcommand{\nHsq}{\,\mathrm{nH}/\square}
\newcommand{\muOcm}{\,\mu\Omega\,\mathrm{cm}}
\newcommand{\wHB}{w_{\mathrm{HB}}}

\begin{document}

\begin{center}
{\Large\bf Microwave calibration and temperature response of granular aluminum
grown on room-temperature and cooled substrates\par}
\vspace{12pt}
{\large Aron Klevansky$^{1}$ and Shay Hacohen-Gourgy$^{1,*}$\par}
\vspace{6pt}
{\small $^{1}$Department of Physics, Technion -- Israel Institute of Technology, Haifa 3200003, Israel\\
$^{*}$Corresponding author: \href{mailto:shayhh@technion.ac.il}{shayhh@technion.ac.il}\par}
\end{center}

\vspace{6pt}
\noindent\textbf{Abstract}\\
Accurate kinetic-inductance estimates are essential for granular-aluminum microwave
circuits. We compare the standard transport estimate with resonator measurements for six
films grown on room-temperature or cooled substrates, each supplying a Hall bar and
eight coplanar-waveguide resonators. With measured device widths, a
coupling-capacitance correction and the midpoint transition temperature, the two
determinations agree within 8\% for all six films. Microwave values reach $4.01\nHsq$
for a room-temperature film and $2.06\nHsq$ for a cooled-substrate film, at resistivities
up to $2.4\times10^{4}\muOcm$. In the three most resistive films the low-temperature
frequency decrease exceeds the Mattis--Bardeen prediction for a gap near the
weak-coupling value tenfold at 0.3\,K; interpreted inductively, its
logarithmic slope is about 3 below 0.3\,K and steepens with temperature, so no single power
law describes it. Agreement of the low-temperature
inductance with transport thus coexists with a temperature response beyond the activated
description, relevant to both circuit design and the electrodynamics of granular
superconductors.

%==============================================================================
\section*{Introduction}

Granular aluminum (grAl) provides sheet kinetic inductances $\Lsq$ in the $\nHsq$ range
and is used in superinductors, fluxonium qubits, parametric amplifiers, and
kinetic-inductance detectors\cite{maleeva,grunhaupt,kamenov,janik}. Circuit design
requires $\Lsq$ at microwave frequencies. Because a resonator test is slow, $\Lsq$ is
usually inferred from dc transport through the dirty-limit estimate\cite{mb}
\begin{equation}
  \Ltr=\frac{\hbar\Rsq}{\pi\Delta_0},\qquad \Delta_0=1.764\,\kB\Tch ,
  \label{eq:dirty}
\end{equation}
where $\Tch$ is the midpoint of the resistive transition and $\Rsq$ the sheet resistance
in the normal state, here taken at 4\,K. This prescription supplies a convenient design
estimate, but its accuracy depends on the applicability of the assumed gap and on
whether the transport structure represents the film of the resonator.

Granularity alone does not imply a failure of Eq.~\eqref{eq:dirty}. For an ideal tunnel
junction between superconductors with equal gaps, the zero-temperature
Ambegaokar--Baratoff relation\cite{ab} gives $I_cR_n=\pi\Delta_0/2e$, so that the
Josephson inductance $L_J=\hbar/2eI_c=\hbar R_n/\pi\Delta_0$ obeys the same
proportionality. If every junction of a network obeys it, the effective low-frequency
inductance and the normal-state resistance of the network inherit it in the linear
regime. This argument assumes a common gap, negligible capacitive dynamics at the
measurement frequency, and no further renormalization by fluctuations, none of which is
guaranteed in a real granular film. Granular aluminum is a network of nanometer-sized
grains coupled through oxide barriers\cite{cohen,deutscher73}; spatial variation of the
gap, electronic disorder, and the distinction between local pairing and global phase
coherence can all cause departures from the estimate, and the electrodynamics of
strongly disordered superconductors is known to depart from the Mattis--Bardeen (MB)
description\cite{khvalyuk}. How accurately Eq.~\eqref{eq:dirty} predicts the microwave
inductance of fabricated grAl is therefore a question for experiment.

Direct tests of Eq.~\eqref{eq:dirty} against a microwave measurement exist mainly for
sputtered films. For sputtered aluminum-oxide wires with sheet resistances of $0.5$ and
$1.5$\,k$\Omega$, Rotzinger \emph{et al.} found the kinetic inductance of resonators in
good agreement with the expectation from the normal-state resistance\cite{rotzinger}.
Zhang \emph{et al.} found resonator values in good agreement with Eq.~\eqref{eq:dirty}
for sputtered films with $\rho<10^{4}\muOcm$, up to about $2\nHsq$, and noted deviations
in a more disordered film\cite{zhang}; Kamenov \emph{et al.} consider the relation
reliable up to $\Rsq\approx0.3$\,k$\Omega$\cite{kamenov}. For evaporated grAl up to
$\rho=3\times10^{3}\muOcm$, Levy-Bertrand \emph{et al.} found the phase stiffness obtained
from resonator kinetic inductances to agree with that obtained from
transport\cite{levybertrand}. In low-resistivity sputtered grAl ($\rho<100\muOcm$), where
the sheet inductance is only a few pH$/\square$, Ramos \emph{et al.} report
resonator-derived values of the same order as, but differing significantly from,
Eq.~\eqref{eq:dirty}\cite{ramos}. For evaporated grAl deposited at room temperature,
resonators with $\Lsq=2.7\pm0.1\nHsq$ have been reported\cite{janik}. Deposition on
cooled substrates yields smaller grains, higher $\Tc$, and superconductivity to much
higher resistivity\cite{cohen,deutscher73,moshe20,deshpande}, and transport-inferred
values near $10\nHsq$ have been projected\cite{moshe20}. To our knowledge,
Eq.~\eqref{eq:dirty} has not been tested with resonators for this growth class.

Here we compare transport and microwave determinations of the sheet kinetic inductance
in three films deposited at room temperature and three deposited on cooled substrates.
Each deposition supplies a Hall bar and a chip containing eight resonators. Measuring the
fabricated widths is essential, because the fractional width changes differ between these
structures and between the two patterning processes. We quantify the agreement obtained
with the measured dimensions, a coupling-capacitance correction, and the midpoint
transition temperature, and find it to be within 8\% for all six films, up to $4.0\nHsq$
for room-temperature films and up to $2.1\nHsq$ and $\rho=2.4\times10^{4}\muOcm$ for
cooled-substrate films. We then examine whether that agreement extends to the temperature
dependence of the microwave response, and find that in the three most resistive films it
does not. The results separate a practical calibration of the low-temperature inductance
from the more model-dependent interpretation of small temperature-dependent frequency
shifts.

%==============================================================================
\section*{Results}

\subsection*{Films, devices, and the two determinations}

Samples A--C were evaporated onto room-temperature silicon substrates to a thickness
$t=22$--$24$\,nm and patterned by lift-off; samples D--F were evaporated to $t=96$--$99$\,nm
onto substrates held at about 113\,K, at about half the oxygen pressure, and patterned by
wet etching (Methods). Each wafer
carried Hall bars and resonator chips from the same deposition and the same patterning
step. Transmission electron microscopy gives mean grain sizes of $2.9$\,nm for sample C
and $2.8$\,nm for a low-resistivity cooled film, consistent with the 2--3\,nm reported for
the two growth classes\cite{deutscher73,deshpande} (Supplementary Note~1).

\begin{figure*}[t]
  \centering
  \begin{minipage}[t]{0.485\textwidth}
  \centering
  \includegraphics[width=\linewidth]{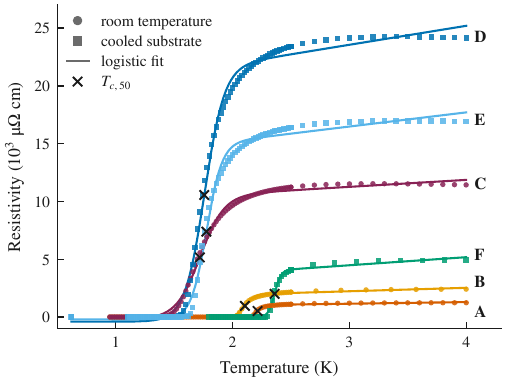}
  \caption{\textbf{Resistive transitions of the six Hall bars.} Lines are logistic fits
  with a linear normal-state background; crosses mark the midpoints $\Tch$.}
  \label{fig:RT}
  \end{minipage}\hfill
  \begin{minipage}[t]{0.485\textwidth}
  \centering
  \includegraphics[width=\linewidth]{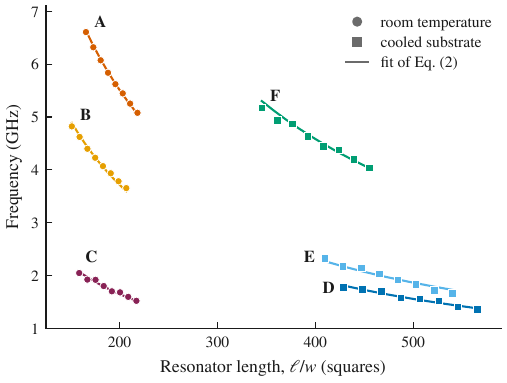}
  \caption{\textbf{Resonance frequencies.} Fundamental resonance frequency versus
  resonator length in squares of the measured center-strip width, $\ell/w$. Circles:
  room-temperature deposition (A--C); squares: cooled substrate (D--F). Lines are fits of
  Eq.~\eqref{eq:f0} with $\Lmw$ as the only free parameter. The uncertainties of the
  fitted frequencies are smaller than the symbols.}
  \label{fig:fN}
  \end{minipage}
\end{figure*}

The resistive transitions of the six Hall bars are shown in Fig.~\ref{fig:RT}; $\Rsq$ at
4\,K and $\Tch$ give $\Ltr$ through Eq.~\eqref{eq:dirty}. Each resonator chip carries
eight capacitively coupled half-wave grAl coplanar-waveguide (CPW) resonators of
different length. The fundamental frequency of a resonator of length $\ell$ is
\begin{equation}
  f_0=\frac{1}{2}\left[\left(C'\ell+2C_c\right)
      \left(L'_g+\frac{\Lmw}{w}\right)\ell\right]^{-1/2},
  \label{eq:f0}
\end{equation}
where $w$ is the measured strip width, $C'$ and $L'_g$ are the geometric capacitance and
inductance per unit length, and $C_c$ is the capacitance between the open end of the
resonator and the feedline, which pulls the frequency down. A single $\Lmw$ per film is
fitted to the eight frequencies (Fig.~\ref{fig:fN}), with $C_c$ obtained from the
coupling quality factors (Methods). All resonators have kinetic-inductance fractions
$\alpha>0.975$, so their frequencies are set by $\Lmw$. Writing the superfluid stiffness
as $\Theta=\hbar^{2}/4e^{2}\Lsq$, we define the effective stiffness factor
\begin{equation}
  \etas\equiv\frac{\Theta_{\mathrm{mw}}}{\Theta_{\mathrm{tr}}}=\frac{\Ltr}{\Lmw},
  \label{eq:etas}
\end{equation}
which is unity when the microwave measurement confirms the transport estimate.

\subsection*{Agreement of the transport and microwave inductances}

\begin{table*}[t]
  \centering
  \caption{\textbf{Film parameters.} A--C: room-temperature deposition, lift-off; D--F:
  cooled substrate, wet etch. $\wHB$ and $w$: SEM-measured widths of the Hall bar and of
  the resonator center strip (design: 10 and $5\,\mu$m), each uncertain by
  $\pm0.1\,\mu$m. $\Rsq$ at 4\,K; $\rho=\Rsq t$. $\Tch$: midpoint of a logistic fit to
  $R(T)$, uncertain by $\pm0.02$\,K, the temperature step between successive points of
  the transport sweep; $\Delta\Tc$: 10--90\% width. $\Ltr$ from Eq.~\eqref{eq:dirty};
  $\Lmw$ from the fit of Eq.~\eqref{eq:f0} to eight resonators, including the coupling
  capacitance; $\etas=\Ltr/\Lmw$. The uncertainty of $\Ltr$ and $\Rsq$ comes from the
  Hall-bar width and, for $\Ltr$, from $\Tch$; the relative uncertainty of $\rho$ is that
  of $\Rsq$. The uncertainty of $\Lmw$ combines the strip width, the coupling capacitance
  and the scatter of the frequencies about the fit. The uncertainty of the ratio assumes
  the two determinations to be independent. Systematic contributions not included in
  these uncertainties are discussed in Methods.}
  \label{tab:films}
  \footnotesize\setlength{\tabcolsep}{3.6pt}
  \begin{tabular}{c c c c r r c c c c c c}
    \toprule
    Sample & $t$ & $\wHB$ & $w$ & $\rho$\phantom{0} & $\Rsq$\phantom{00000} & $\Tch$ &
    $\Delta\Tc$ & $\Ltr$ & $\Lmw$ & $\Lmw/\Ltr$ & $\etas$ \\
     & (nm) & ($\mu$m) & ($\mu$m) & ($\mu\Omega$\,cm) & ($\Omega/\square$)\phantom{000} & (K) & (K) &
     (nH/$\square$) & (nH/$\square$) & & \\
    \midrule
    A & 24 & 11.5 & 6.65 & 1\,235  & $514\pm5$     & 2.21 & 0.12 & $0.320\pm0.004$ & $0.312\pm0.005$ & $0.97\pm0.02$ & 1.03 \\
    B & 23 & 11.2 & 6.29 & 2\,408  & $1\,047\pm9$  & 2.11 & 0.18 & $0.685\pm0.009$ & $0.738\pm0.012$ & $1.08\pm0.02$ & 0.93 \\
    C & 22 & 11.0 & 5.99 & 11\,430 & $5\,196\pm47$ & 1.72 & 0.45 & $4.16\pm0.06$   & $4.01\pm0.07$   & $0.96\pm0.02$ & 1.04 \\
    \addlinespace
    D & 96 & 7.8 & 2.56 & 24\,140 & $2\,515\pm32$ & 1.76 & 0.37 & $1.97\pm0.03$   & $2.06\pm0.07$   & $1.05\pm0.04$ & 0.96 \\
    E & 98 & 7.8 & 2.68 & 16\,920 & $1\,726\pm22$ & 1.78 & 0.29 & $1.34\pm0.02$   & $1.37\pm0.05$   & $1.02\pm0.04$ & 0.98 \\
    F & 99 & 7.4 & 3.18 & 4\,932  & $498\pm7$     & 2.36 & 0.12 & $0.291\pm0.005$ & $0.285\pm0.008$ & $0.98\pm0.03$ & 1.02 \\
    \bottomrule
  \end{tabular}
\end{table*}

\begin{figure*}[t]
  \centering
  \includegraphics[width=\textwidth]{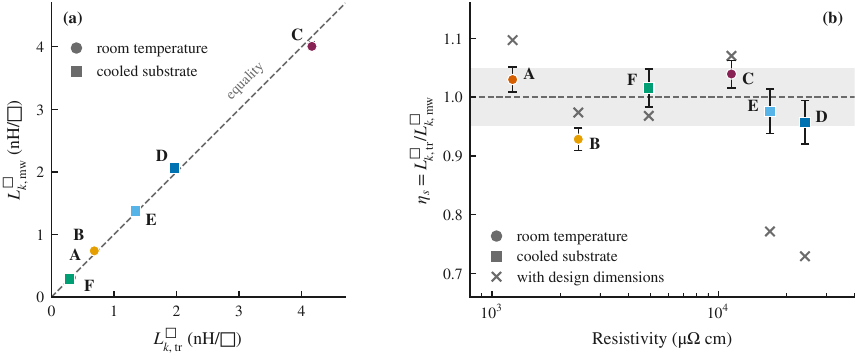}
  \caption{\textbf{Transport versus microwave sheet inductance.} (a) Microwave sheet
  inductance versus the transport estimate of Eq.~\eqref{eq:dirty}, both evaluated with
  the SEM-measured widths; dashed line: equality. (b) Effective stiffness factor
  $\etas=\Ltr/\Lmw$ versus resistivity. Error bars: the implemented uncertainty budget of
  Table~\ref{tab:films} (strip and Hall-bar widths, coupling capacitance, frequency
  scatter, and $\Tch$). The shaded band of $\pm5\%$ is a guide to the scale of the
  systematic contributions discussed in Methods, not a statistically calibrated confidence
  band. Gray crosses: values obtained when the design dimensions are used for both
  structures (plotted at the same $\rho$); D and E then fall 23--27\% below unity.}
  \label{fig:comparison}
\end{figure*}

Table~\ref{tab:films} lists the six films and Fig.~\ref{fig:comparison} compares the two
determinations. For the room-temperature films, $\Lmw/\Ltr=0.97$, $1.08$ and $0.96$ for A,
B and C, from $0.31$ to $4.01\nHsq$. Sample C ($\Rsq=5.2$\,k$\Omega$, $\Tch=1.72$\,K) has
$\Lmw=4.01\pm0.07\nHsq$ against $\Ltr=4.16\pm0.06\nHsq$. This is about 50\% above the
$2.7\nHsq$ reported for resonators of room-temperature evaporated grAl in
ref.~\citen{janik} and, to our knowledge, the largest resonator-calibrated sheet
inductance for this growth class. Its resistive transition is the broadest of the six
($\Delta\Tc=0.45$\,K), yet the midpoint prescription holds. For the cooled-substrate
films, $\Lmw/\Ltr=1.05$, $1.02$ and $0.98$ for D, E and F, including the two most resistive
films of the set ($\rho=1.7$ and $2.4\times10^{4}\muOcm$). The largest sheet inductance
reached with a cooled film is $2.06\nHsq$ (sample D).

Over the six films the ratio $\Lmw/\Ltr$ ranges from $0.964$ to $1.077$. The mean signed
discrepancy is $+1.1\%$ and the root-mean-square discrepancy $4.3\%$; without the coupling
correction the mean would be $+4\%$ and the largest deviation 12\%. The deviations are not
ordered by $\rho$, $\Rsq$, or $\Lsq$ [Fig.~\ref{fig:comparison}(b)]. These are
descriptive statistics for six films, not an uncertainty of a universal calibration law.
Sample B has the largest discrepancy, $+7.7\%$, about 3.5 times the quadrature sum of the
two quoted inductance uncertainties. Summed over the six films, the squared differences
normalized in this way give $\chi^2=18.8$, so the quoted uncertainties do not account for
the full scatter: an additional, independent film-to-film contribution of about 3.4\%
would. Geometry or spatial variation of the film between the Hall-bar and resonator sites
could contribute, but the present data do not determine the cause. The conclusion is also
specific to the midpoint transition temperature: with the 10\% or 90\% points of the
transition instead, $\Lmw/\Ltr$ spans $0.84$--$1.09$ for C and $0.94$--$1.16$ for D
(Supplementary Note~3 and Supplementary Table~2).

For circuit design the relevant quantity is the frequency. With geometry and capacitance
fixed and $\alpha>0.975$, a frequency predicted from $\Ltr$ differs from the measured one by
$f_{\mathrm{tr}}/f_{\mathrm{mw}}-1\simeq(\Lmw/\Ltr)^{1/2}-1$, which is at most $3.8\%$ (sample
B) and below $2.3\%$ for the other five films.

\subsection*{Sensitivity to the widths}

Both determinations scale with a width: $\Ltr\propto\wHB$, and $\Lmw$ nearly in proportion
to $w$. For the lift-off films the SEM widths raise the transport values by 10--15\% and
the microwave values by 13--22\% relative to the design dimensions, so their ratio changes
by about 5\%. For the etched films both values fall, but unequally, because the same loss
of about $1\,\mu$m per side is a larger fraction of the $5\,\mu$m strip than of the
$10\,\mu$m Hall bar. With the design dimensions D and E would show $\Lmw/\Ltr=1.37$ and
$1.30$ [gray crosses in Fig.~\ref{fig:comparison}(b)], an apparent excess that grows with
$\rho$ and could be mistaken for a breakdown of Eq.~\eqref{eq:dirty}. With the design
dimensions the other four films agree within 9\% as well, although their absolute values
are then off by 9--42\%. In practice, the etched strips contain between one and a half and
two times the drawn number of squares, so the width bias of the process has to be measured
or compensated in the layout.

\subsection*{Temperature dependence of the microwave response}

\begin{figure*}[t]
  \centering
  \includegraphics[width=\textwidth]{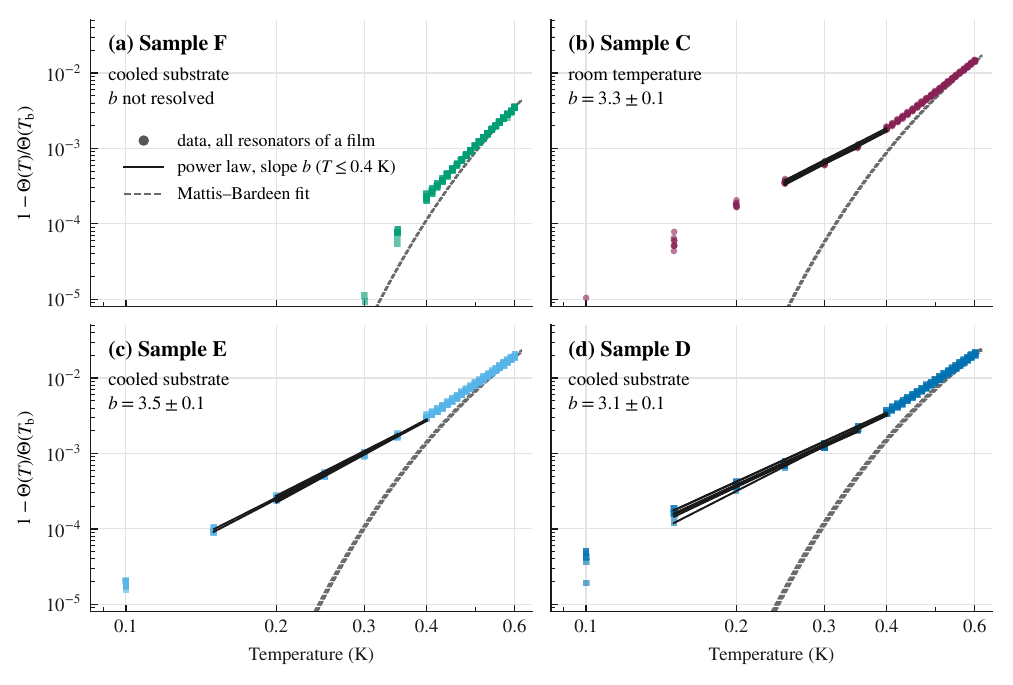}
  \caption{\textbf{Stiffness suppression at low temperature.} Suppression
  $1-\Theta(T)/\Theta(\Tb)$ of the superfluid stiffness relative to its value at the base
  temperature $\Tb$ of each sweep, obtained from the resonance frequencies with
  Eq.~\eqref{eq:theta} under the assumption of an inductive frequency shift, for all
  resonators of four films in order of increasing resistivity: (a) the low-resistivity
  cooled film F, (b) the room-temperature film C, and (c), (d) the two most resistive
  cooled films E and D (seven resonators for D, eight for the others). Only points with a
  positive suppression can be shown on these axes. Solid lines: restricted-range power-law
  fits of slope $b$ (Table~\ref{tab:fits}) to the points at $T\le0.4$\,K whose suppression exceeds twice the
  propagated frequency uncertainty; points that fail this criterion are shown but not
  fitted. The lines describe the fitted interval and are not asymptotic laws. Dashed lines:
  fits of the activated Mattis--Bardeen form, Eq.~\eqref{eq:mb}, one per resonator, which
  fall away from the measurement below about $0.35$\,K.}
  \label{fig:stiffness}
\end{figure*}

Temperature sweeps from the base temperature (15--62\,mK) to 600\,mK were obtained for 46
resonators and converted to the
stiffness relative to its value at the base temperature $\Tb$ of the sweep, assuming the
frequency shift to be inductive (Methods). The six films fall into two groups
(Fig.~\ref{fig:stiffness}, Table~\ref{tab:fits}). In C, D and E the suppression
$1-\Theta(T)/\Theta(\Tb)$ is resolved down to $0.15$--$0.25$\,K, and the resolved
low-temperature frequency decrease is larger than predicted by the fitted activated MB
expression, whose gap lies near the weak-coupling value: at $0.3$\,K the measured
suppression exceeds the fitted MB curves by a factor of 9--12, and the MB reduced $\chi^2$ is
9 for C and 140--160 for D and E. Within the MB description, activation across a gap near the
weak-coupling value cannot account for the low-temperature shift in these films. If the
shift is attributed to inductance, the baseline-referenced suppression has logarithmic
slopes $b=3.3$, $3.1$ and $3.5$ over the retained points below 0.4\,K (Table~\ref{tab:fits}),
a behavior reminiscent of amorphous InO$_x$\cite{khvalyuk}.

To test whether these slopes represent a stable exponent, we refitted the signed
frequencies of every resonator directly with a power law $u=A\,(T/1\,\mathrm{K})^{b}$ and
the zero-temperature frequency as a free parameter, in windows ending at 0.30, 0.35 or
0.40\,K and starting at the base temperature, 0.10\,K or 0.15\,K (Methods and
Supplementary Note~7). The fitted exponent is not stable. In all three films it increases
with the upper limit of the window, from $b_{0.30}=3.0$--$3.3$ to $b_{0.40}=3.6$--$3.9$
(Table~\ref{tab:fits}; the uncertainties are jackknife estimates over the shared
temperature points, four to eight times the statistical fit errors), and a single power
law up to 0.4\,K leaves residuals of 20--30\,kHz, against 3--8\,kHz up to 0.3\,K.
Correspondingly, the local logarithmic slope of the suppression is 2.9--3.5 between 0.2
and 0.3\,K and increases to about 4 at 0.4\,K and 4.5--5.2 at 0.5\,K, where it approaches the
exponents of the global fits (Supplementary Fig.~5). The low-temperature response is
therefore not a single power law over the measured range: $b_{0.30}\approx3$ is the slope at
the lowest resolved temperatures, and the data do not establish an asymptotic exponent.
Within each of these films the suppression at 0.3\,K varies by only 3--5\% between
resonators whose frequencies span a factor of 1.3--1.4, with no significant dependence on
frequency ($d\ln u/d\ln f$ between $0.0\pm0.1$ and $-0.2\pm0.2$).

The global power-law fits and the low-temperature slopes quantify different aspects of the
data. The global fits, with exponents $p\simeq4.5$--$7.3$, are compared with the activated
model over the full sweep (Supplementary Table~5); their advantage in the Akaike
information criterion, $\Delta\mathrm{AIC}=-626$, $-729$ and $-886$ for C, D and E, is
therefore not a direct test of the low-temperature exponent $b$.

\begin{figure*}[t]
  \centering
  \includegraphics[width=\textwidth]{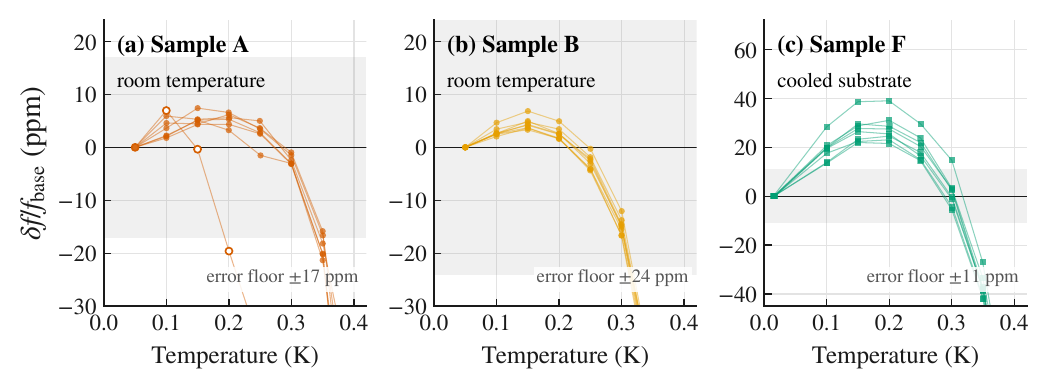}
  \caption{\textbf{Frequency rise at the lowest temperatures.} Signed frequency shift
  $\delta f/f_{\mathrm{base}}$ relative to the base-temperature frequency
  $f_{\mathrm{base}}=f_{\mathrm{b}}$ of Eq.~\eqref{eq:theta} for the three least
  resistive films (a) A, (b) B and (c) F, on a linear axis. Each line connects the points
  of one resonator; open symbols: one resonator of A that is an outlier with respect to the
  rest of its chip. Below about $0.25$\,K the frequency of every resonator rises, by
  3--7\,ppm in A and B and 20--40\,ppm in F, before it falls. These points have a negative
  stiffness suppression and cannot appear in Fig.~\ref{fig:stiffness}, which is why $b$ is
  not resolved in these films. Gray band: the error floor of the fits. The sweeps of F start
  at 15--17\,mK.}
  \label{fig:lowT}
\end{figure*}

For A, B and F no low-temperature suppression exponent is resolved under the adopted
criterion, because no suppression is resolved below about $0.35$\,K (Fig.~\ref{fig:lowT}).
This does not imply that the activated model describes their complete temperature sweeps.
In particular, F has $\chi^2_{\nu,\mathrm{MB}}=19.6$, compared with
$\chi^2_{\nu,\mathrm{PL}}=1.85$ for the global power law, and $\Delta\mathrm{AIC}=-521$;
under the adopted weighting the global MB fit is inadequate for F despite the absence of a
resolved low-temperature exponent. For A and B the two models fit about equally well in
absolute terms (reduced $\chi^2=1.4$--$2.1$ for MB against $1.0$--$1.6$ for the power law),
and the formal preference for the power law ($\Delta\mathrm{AIC}=-47$ and $-56$) comes from
the steep part of the curves above $0.35$\,K. Restricted-range refits of A, B and F return
exponents of 6--12 that change strongly with the window, reflecting the frequency rise
discussed below. The MB gaps of A and B, $3.95$ and $3.80$\,K, are close
to the $\Delta/h\approx87$--$88$\,GHz ($4.2$\,K) that describes grAl resonators of
$\rho\lesssim4\times10^{3}\muOcm$ above $0.36$\,K\cite{winkel}.

\begin{table}[t]
  \centering
  \caption{\textbf{Fits to the temperature dependence.} $\Delta_{\mathrm{MB}}$: effective gap
  returned by the fit of Eq.~\eqref{eq:mb}, averaged over the resonators of a film and also
  given relative to the weak-coupling value; it is a model parameter, not a spectroscopic
  measurement. $b$: slope of $\ln[1-\Theta(T)/\Theta(\Tb)]$ against $\ln T$ for
  $T\le0.4$\,K, using only points whose suppression exceeds twice the propagated frequency
  uncertainty, with its statistical uncertainty (dash: not resolved under this criterion);
  these are the slopes of Fig.~\ref{fig:stiffness}. $b_{0.30}$, $b_{0.40}$: exponents of
  power-law fits to the signed frequencies with a free zero-temperature frequency, from the
  base temperature to 0.30 or 0.40\,K, averaged over the resonators of a film, with jackknife
  uncertainties over the temperature points. $\chi^{2}_{\nu,\mathrm{MB}}$: reduced
  chi-squared of the MB fit; $\Delta\mathrm{AIC}=\mathrm{AIC}_{\mathrm{PL}}-\mathrm{AIC}_{\mathrm{MB}}$
  per film for the global power-law and MB fits (negative favors the power law).}
  \label{tab:fits}
  \small\setlength{\tabcolsep}{5pt}
  \begin{tabular}{c c c c c c r r}
    \toprule
    & $\Delta_{\mathrm{MB}}/\kB$ & $\Delta_{\mathrm{MB}}/$ & $b$ & $b_{0.30}$ & $b_{0.40}$ & $\chi^{2}_{\nu,\mathrm{MB}}$ & $\Delta$AIC \\
    & (K) & $1.764\,\kB\Tch$ & & & & & \\
    \midrule
    A & 3.95 & 1.01 & --          & --          & --          & 2.1  & $-47$ \\
    B & 3.80 & 1.02 & --          & --          & --          & 1.4  & $-56$ \\
    C & 3.21 & 1.06 & $3.3\pm0.1$ & $3.0\pm0.3$ & $3.7\pm0.5$ & 9.4  & $-626$ \\
    D & 3.00 & 0.97 & $3.1\pm0.1$ & $3.0\pm0.1$ & $3.6\pm0.3$ & 140  & $-729$ \\
    E & 3.03 & 0.97 & $3.5\pm0.1$ & $3.3\pm0.1$ & $3.9\pm0.3$ & 158  & $-886$ \\
    F & 3.98 & 0.96 & --          & --          & --          & 19.6 & $-521$ \\
    \bottomrule
  \end{tabular}
\end{table}

At the lowest temperatures the resonance frequency of the less resistive films first rises
before it falls (Fig.~\ref{fig:lowT}). The rise is 3--7\,ppm (16--45\,kHz) in A and B and
20--40\,ppm in F, with a maximum at $0.10$--$0.20$\,K. In A and B it is smaller than the
error floor of an individual point, but it has the same sign and shape in every resonator
of a chip; it is why no exponent can be resolved in these films, since the suppression
becomes positive only above about $0.3$\,K, leaving too few resolved points below $0.4$\,K
for a slope. In C it is at most 11\,ppm, and in D and E none is seen. Winkel \emph{et
al.}\cite{winkel} report the same behavior in low-loss grAl resonators of
$\rho=0.8$--$3.8\times10^{3}\muOcm$, with a rise of up to 50\,kHz and a maximum at
100--200\,mK. They show that the standard two-level-system (TLS) model\cite{gao} gives
neither its sign at the lowest temperatures nor its size, and attribute it to
quasiparticles tunneling between grains with different gaps. Our A and
B agree with their observation in size and temperature; the larger rise in F, whose
internal quality factor is by far the lowest of the six, may in addition contain a TLS
contribution, and our data do not separate the two. These small upward shifts are
suggestive but do not by themselves establish a microscopic mechanism. In C, D and E the
downward shift at $0.3$\,K (300--700\,ppm) exceeds the rise by more than an order of
magnitude, so it cannot account for the low-temperature slope; because it has the opposite
sign and is relatively largest at the lowest temperatures, it would bias $b$ upward if
anything.

The MB fits return effective gaps within about 6\% of $1.764\,\kB\Tch$ for every film
(Table~\ref{tab:fits}). These parameters are not independent spectroscopic measurements:
where a non-activated contribution is present, an activated fit absorbs it into the gap,
and where the fit is inadequate, the proximity of the gap to the weak-coupling value
validates neither the model nor its use in Eq.~\eqref{eq:dirty}. Substituting the fitted
gaps into Eq.~\eqref{eq:dirty} does not improve the calibration: $\Lmw/\Ltr$ then ranges
from $0.94$ to $1.10$, and the discrepancy of B grows to 10\% (Supplementary Table~5). Two
quantitative features of InO$_x$ are not reproduced. The slope near 3 at the lowest
resolved temperatures is about twice the
$b\simeq1.6$ of ref.~\citen{khvalyuk}, although the stiffnesses of C, D and E
($\Theta/\kB=2.0$--$5.7$\,K) lie inside the range studied there. And the temperature scale
of the global power law does not track the stiffness: the global fits give
$T_0=A^{-1/p}\,\mathrm{K}=1.3$--$1.5$\,K for all six films, while $\Theta/\kB$ varies from
$2.0$ to $27$\,K. In the same windows, an activated law with a free gap leaves residuals of
80--270\,kHz, and a small-gap exponential $u=B\,e^{-\Delta_{\mathrm{eff}}/\kB T}$, with
$\Delta_{\mathrm{eff}}/\kB=0.8$--$1.5$\,K depending on the window, leaves residuals 2.5--5
times larger than the power law in D and E, and similar to (up to 0.3\,K) or twice (up to
0.4\,K) those of the power law in C. A small-gap activated contribution of the kind expected
at the lowest temperatures\cite{khvalyuk} therefore cannot be excluded. Restricted-range power laws, small-gap activated contributions, and
additional reactive responses are therefore not uniquely distinguished by the present
data. In absolute terms the temperature dependence is small: in D and E,
$1-\Theta(T)/\Theta(\Tb)\approx10^{-3}$ at $0.3$\,K and $\approx2\times10^{-2}$ at $0.6$\,K.

%==============================================================================
\section*{Discussion}

The microwave inductance and the midpoint-based transport estimate agree within 8\% in the
six films studied here, covering both growth classes, thicknesses from 22 to 99\,nm, sheet
resistances from $0.5$ to $5.2$\,k$\Omega$, and resistivities from $1.2\times10^{3}$ to
$2.4\times10^{4}\muOcm$. This supports the practical use of Eq.~\eqref{eq:dirty} over the
measured range, provided that the fabricated dimensions are used and the loading of the
resonators by their coupling capacitors is included. For cooled-substrate grAl this is, to
our knowledge, the first comparison of the transport estimate with a resonator
measurement. The conclusion is an empirical comparison for these films. It does not
establish a universal 8\% accuracy, a unique microscopic origin of the inductance, or the
validity of the weak-coupling gap relation independently of the transport prescription;
the projected $10\nHsq$\cite{moshe20} lies at higher resistivity than our films and is not
covered by it. The choice of the transition temperature is not immaterial: taking the 10\%
or the 90\% point of the fitted transition instead of the midpoint would change $\Ltr$ by
$+15\%$ or $-12\%$ for sample C, by about $\pm10\%$ for D and E, and by less than 5\% for
A, B and F.

Part of the remaining uncertainty is intrinsic to comparing two sites. A single width is
assigned to each structure, and the Hall bars and resonators sit millimeters apart on the
wafer, so a difference of several percent in the local $\Rsq$ cannot be excluded; the
excess scatter of about 3\% found above is of this size. A measurement that removes both
the width and the position dependence is the normal-state resistance of the resonator
strips themselves: for a strip of $N$ squares, the total kinetic inductance and the total
normal-state resistance scale identically with the true width and with the local sheet
resistance, so that
\begin{equation}
  \frac{L_{k,\mathrm{tot}}}{R_{n,\mathrm{tot}}}=\frac{\hbar}{\pi\Delta_0}
  \label{eq:ratio}
\end{equation}
if Eq.~\eqref{eq:dirty} holds, independent of $w$ and of the position on the wafer.

The temperature-dependent response places a distinct constraint on the interpretation. In
C, D and E the low-temperature frequency decrease exceeds the MB prediction for a gap near
the weak-coupling value, despite the approximate agreement of the low-temperature
inductance with Eq.~\eqref{eq:dirty}. If the frequency shifts are predominantly inductive,
they indicate an additional temperature dependence of the effective stiffness that does
not affect its low-temperature value at the level of our calibration. In the network
picture of the Introduction, the low-temperature inductance is set by the average ratio of
normal resistance to gap, whereas the temperature dependence is sensitive to the
lowest-energy excitations; models of grAl as a network of grains with a distribution of
gaps\cite{winkel} and of strongly disordered superconductors\cite{khvalyuk} provide context
for such a separation, but not a mechanism identification. Because the logarithmic slope
increases continuously with temperature, the response is better described as a crossover
than as a single power law, and the present window does not determine its low-temperature
limit, which could be a power law with an exponent near 3, a small-gap activated response,
or a combination of reactive contributions.

Two features limit causal comparisons. First, the growth groups differ in thickness,
patterning and oxygen pressure as well as in substrate temperature, so the data do not isolate cooling as the
origin of their differences. Second, the three films with the clearest excess
low-temperature response also have the lowest resonance frequencies, 1.3--2.3\,GHz against
3.6--6.6\,GHz for A, B and F (Fig.~\ref{fig:fN}). Material parameters and measurement
frequency are therefore correlated across this sample set. Within each of C, D and E,
however, the suppression does not depend significantly on frequency over a factor of
1.3--1.4; a dependence of that size would change the suppression by well under a factor of
two over the factor of about three in frequency that separates the two groups, whereas A, B
and F show no resolved suppression at 0.3\,K at all. Frequency shifts alone nevertheless
do not uniquely identify a mechanism of the stiffness without bounding changes in
capacitance, loading, and nonequilibrium response.

For circuit design the distinction is practical: approximate agreement of the
base-temperature inductance with transport is compatible with a temperature drift that the
activated model does not describe. In the most resistive films the resonance frequency
still drifts at $0.15$\,K, the lowest temperature at which we resolve the suppression;
whether the drift stops at lower temperature, as an activated law with a small effective
gap would imply, our data cannot tell. Likewise, the internal quality factors, of
$(0.5$--$2.3)\times10^{5}$ for the most resistive cooled films D and E, characterize the applied readout
conditions; without a calibration of the input line they should not be interpreted as
single-photon performance.

In summary, microwave resonators and transport structures from six granular-aluminum
depositions give sheet inductances differing by at most 8\% when measured widths, coupling
corrections and the midpoint transition temperature are used, with microwave values up to
$4.01\nHsq$ for a room-temperature film and $2.06\nHsq$ for a cooled-substrate film. The
temperature-dependent microwave response contains additional structure beyond the tested
activated model, most clearly in the three most resistive films. Three extensions follow.
Cooled-substrate films of higher resistivity, toward the projected $10\nHsq$, should be
calibrated in the same way. The normal-state resistance of the resonator strips tests
Eq.~\eqref{eq:ratio} independently of width and wafer position. And an independent
determination of the gap by tunneling or terahertz spectroscopy, a lower base temperature,
a wider temperature window and resonators of different frequency made from the same film
would allow the activated and non-activated contributions to be separated and the
low-temperature limit of the response to be determined in every film.

%==============================================================================
\section*{Methods}

\subsection*{Film growth}
Aluminum was electron-beam evaporated at $0.3$\,nm/s onto high-resistivity silicon (2\,in,
$260\,\mu$m) after oxygen had been admitted to the chamber. Samples A--C were deposited at
room temperature (about $22$\,$^{\circ}$C), after a base pressure below
$2.0\times10^{-7}$\,Torr had been reached, to a thickness $t=22$--$24$\,nm and patterned by
lift-off. Samples D--F were deposited to $t=96$--$99$\,nm with the substrate clamped
through a copper plate to a liquid-nitrogen cold finger (estimated substrate temperature
$113\pm5$\,K), after a base pressure below $1.5\times10^{-7}$\,Torr in the lower chamber and
titanium gettering for 1\,min, then patterned by wet etching in aluminum etchant (5\,min,
45\,$^{\circ}$C). The chamber pressure with oxygen admitted, recorded just before the
aluminum evaporation, was $3.0$, $3.3$ and $3.4\times10^{-5}$\,Torr for A, B and C, read at
the gauge of the upper chamber. That gauge had failed before the cooled depositions, for
which the gauge of the lower chamber read $6.6$, $6.9$ and $7.1\times10^{-6}$\,Torr for D,
E and F. A linear calibration between the two gauges from earlier evaporations
($R^2=0.993$, covering $2$--$19\times10^{-6}$\,Torr in the lower chamber) converts these to
$1.38$, $1.44$ and $1.48\times10^{-5}$\,Torr in the upper chamber, uncertain by up to about
15\% from the scatter of the calibration points. These are gauge readings of the total
pressure, not corrected for the gas species; with base pressures two orders of magnitude
lower, they are dominated by the admitted oxygen. The cooled films were therefore grown
at about half the oxygen pressure of the room-temperature films. Within each growth class
the pressure differs by at most 13\%, whereas the resistivity varies by factors of 9 (A--C)
and 5 (D--F), and among the cooled films the recorded pressure does not order the
resistivity. Thicknesses were measured by stylus profilometry. Each
wafer carried Hall bars and resonator chips; the two structures were therefore separated
laterally on the wafer but came from the same deposition and the same patterning step.
Transmission electron microscopy (TEM) on a room-temperature film from this series
(sample C) gave a mean grain size of $2.9$\,nm, and on a low-resistivity cooled film
$2.8$\,nm (Supplementary Note~1). Elemental TEM line scans show a surface oxide of about
5\,nm, no resolvable oxide at the silicon interface, and, for a 150\,nm cooled film, a
composition that is uniform through the thickness. The resistivities quoted use the total
thickness, $\rho=\Rsq t$, and therefore overestimate the resistivity of the thin films by
up to the oxide fraction.

\subsection*{Dimensions}
The Hall bars are drawn $10\,\mu$m wide with $1500\,\mu$m between the voltage contacts, and
the resonators with a $5\,\mu$m center strip and a $30\,\mu$m gap to the ground plane. The
fabricated widths, measured by scanning electron microscopy (SEM), differ from these and
are listed in Table~\ref{tab:films}. Structures patterned by lift-off are wider than drawn
(Hall bars $11.0$--$11.5\,\mu$m, center strips $6.0$--$6.7\,\mu$m, gap $28.5\,\mu$m),
because exposure, development, and the oxygen-plasma ashing all widen the opening in the
resist into which the film is deposited. Structures patterned by wet etching are narrower
than drawn (Hall bars $7.4$--$7.8\,\mu$m, center strips $2.56$--$3.18\,\mu$m), because the
same steps narrow the resist line that protects the film and the isotropic etch undercuts
it. Both are displacements of the edges, of $+0.5$ to $+0.8\,\mu$m and about $-1\,\mu$m per
side, so the relative change is larger for the resonator strips than for the Hall bars.
All Hall bars and all center strips were measured, each at several positions
(Supplementary Note~2). The strip width of a chip is the mean of all its readings, whose
standard deviation is $0.04$--$0.15\,\mu$m, and we take $\pm0.1\,\mu$m as the uncertainty of
the widths. The gap is $28.2$--$28.7\,\mu$m on the three lift-off chips, for which we use
$28.5\,\mu$m, and $29.6$--$31.9\,\mu$m on the etched chips, for which we use the design
value. Changing the gap by $1\,\mu$m alters $\Lmw$ by less than 1\%.

\subsection*{Transport}
Four-terminal resistance of the Hall bars was measured from 0.5\,K to 4\,K
(Fig.~\ref{fig:RT}). We take $\Rsq$ as the resistance at 4\,K divided by the number of
squares $1500\,\mu\mathrm{m}/\wHB$, with $\wHB$ the measured Hall-bar width. The transition
temperature $\Tch$ is the midpoint of a logistic fit to $R(T)$ with a linear normal-state
background; $\Delta\Tc$ is the 10--90\% width. Equation~\eqref{eq:dirty} then gives $\Ltr$.

\subsection*{Resonators}
Each resonator chip (8.5\,mm square) carried an aluminum feedline and ground plane and
eight capacitively coupled half-wave grAl CPW resonators, drawn with lengths of
$N_{\mathrm{des}}=190$--$290$ squares of the $5\,\mu$m design width, following
ref.~\citen{janik}. Complex transmission was measured at the base temperature of the
dilution refrigerator, 12--16\,mK (74\,mK for E), over spans of 5--40\,MHz with 1001 points.
The resonance frequencies used in Eq.~\eqref{eq:f0} were obtained from circle
fits\cite{probst}. The quality factors and coupling capacitances quoted here are instead
from a direct least-squares fit of the complex transmission to the notch-type resonator
model\cite{probst}, with a complex background linear in frequency (Supplementary Note~4). For
every resonator this fit leaves smaller residuals than the original circle fits, which,
with as few as two to eight points across the line in several sweeps, underestimated the
depth of the resonance; its resonance frequencies agree with those of the circle fits within
$4\times10^{-5}$, except for three broad resonances of F that extend beyond the sweep
($5\times10^{-4}$). The output power of the network analyzer was between $-70$ and
$-40$\,dBm, depending on the film (Supplementary Table~4); the power at the chip is lower
by the attenuation of the input line, which was not calibrated, so we do not quote photon
numbers. In every case the resonance frequency did not shift with power at the level used.
Internal quality factors at these powers were $(0.5$--$2.3)\times10^{5}$ for the two most
resistive cooled films D and E, $(1.8$--$3.0)\times10^{3}$ for F, and $(0.9$--$4.4)\times10^{5}$
for the room-temperature films A and C; the resonators of B are strongly overcoupled
($Q_c\approx(1$--$7)\times10^{4}$), so their $Q_i\gtrsim8\times10^{5}$ is poorly constrained
(Supplementary Table~3). Two resonators of A whose sweeps do not resolve the line shape are
excluded from these values. Representative fits are shown in Supplementary Fig.~4.

In Eq.~\eqref{eq:f0}, $\ell=N_{\mathrm{des}}\times5\,\mu\mathrm{m}+(w-5\,\mu\mathrm{m})$,
since the ends of the strip are displaced by the same amount as its sides. The geometric
capacitance and inductance per unit length $C'$ and $L'_g$ are computed for the measured
cross-section by conformal mapping including the finite film thickness\cite{ramos}, for a
substrate permittivity $\varepsilon_r=11.45$. The kinetic inductance is taken as uniformly
distributed across the center strip. Using the convention of Clem\cite{clem}, the Pearl
screening length\cite{pearl} is
\begin{equation}
  \Lambda=\frac{2\lambda^{2}}{t}=\frac{2\Lsq}{\mu_0},
  \label{eq:pearl}
\end{equation}
which for the microwave inductances of Table~\ref{tab:films} is $0.46$--$6.4$\,mm, far
exceeding the measured strip widths of $2.56$--$6.65\,\mu$m and supporting the
uniform-current approximation. In units of the measured width the resonators contain
$150$--$220$ squares on the lift-off chips and $340$--$570$ squares on the etched chips.

The coupling capacitance is obtained from the coupling quality factors
$Q_c=1/\mathrm{Re}(Q_c^{-1})$ of the resonator fits. For a half-wave resonator of impedance $Z_r=[(L'_g+\Lmw/w)/C']^{1/2}$ coupled at one
end to a feedline of impedance $Z_0=50\,\Omega$,
\begin{equation}
  Q_c=\frac{\pi}{Z_r Z_0\,(\omega C_c)^{2}},\qquad
  \frac{\delta f}{f}=-\frac{C_c}{C'\ell}.
  \label{eq:pull}
\end{equation}
Because $Z_r$ depends on $\Lmw$, the two are determined self-consistently. All resonators of
a chip have the same coupling geometry, so one $C_c$ per chip is used, the median over its
resonators. We find $C_c=1.8$--$1.9$\,fF for the lift-off chips, whose strips end
$3.7$--$5.0\,\mu$m from the feedline, and $1.0$--$1.6$\,fF for the etched chips, whose
narrower strips end $6.4$--$7.1\,\mu$m from it. The pull is $-0.9$ to $-2.2\%$ in frequency,
and including it lowers $\Lmw$ by 2.1--3.7\% (Supplementary Table~3). Compared with the
coupling capacitances from the original circle fits, this changes $\Lmw$ by $+0.03$ to
$+0.19\%$ for A--E and by $-0.46\%$ for F.

\subsection*{Uncertainties}
The quoted uncertainty of $\Lmw$ combines the adopted strip-width uncertainty of
$\pm0.1\,\mu$m (1.1--3.1\%), the spread of $C_c$ between the resonators of a chip
(0.3--1.0\%), and the scatter of the eight frequencies about the fit (0.3--1.8\%). The
uncertainty of $\Ltr$ combines the Hall-bar width (about 1\%) and the uncertainty of $\Tch$.
These quantities describe the uncertainty budget implemented in the present extraction.
They do not include all contributions to the absolute calibration. The substrate
permittivity, uncertain by about $\pm2\%$, enters all films in a correlated way. The
fringing capacitance of the open ends to ground, which Eq.~\eqref{eq:f0} neglects, would
lower $\Lmw$ by up to a few percent; its fractional effect depends on the length and
geometry of each resonator, so it is not a common offset. Differences between the
Hall-bar and resonator locations on the wafer are not quantified. A single symmetric
uncertainty common to all films would not describe these effects, and they are therefore
not included in the error bars. The convention for the transition temperature is examined
separately (Supplementary Note~3). Uncertainties of the ratio $\Lmw/\Ltr$ treat the two
determinations as independent.

\subsection*{Temperature dependence}
Resonance frequencies were recorded from the base temperature to 600\,mK, at 28 temperatures, for 46
resonators (seven on chips A and D, eight on the others). Attributing the frequency shift
to the kinetic inductance, the stiffness relative to its value at the base temperature
$\Tb$ of the sweep follows from
\begin{equation}
  \frac{\Theta(T)}{\Theta(\Tb)}=\frac{\alpha}{\left[f_{\mathrm{b}}/f(T)\right]^{2}-1+\alpha},
  \qquad f_{\mathrm{b}}=f(\Tb),
  \label{eq:theta}
\end{equation}
with the kinetic-inductance fraction $\alpha$ fixed by the fit of Eq.~\eqref{eq:f0} and the
capacitance and geometric inductance assumed independent of temperature. Here $\Tb$ is
50\,mK for A--D, 61--62\,mK for E and 15--17\,mK for F. Two models for the
suppression $u(T)=1-\Theta(T)/\Theta(0)$ were fitted to the frequencies $f(T)=f_0[1-\alpha+
\alpha/(1-u(T))]^{-1/2}$ of each resonator, with the zero-temperature frequency $f_0$ as a
free parameter: a global power law $u=A\,(T/1\,\mathrm{K})^{p}$\cite{khvalyuk}, with free
parameters $f_0$, $A$ and $p$, and the activated MB form\cite{zmuidzinas}
\begin{equation}
  u(T)=\left[\sqrt{\frac{2\pi\kB T}{\Delta}}+2e^{-\zeta}I_0(\zeta)\right]e^{-\Delta/\kB T},
  \qquad \zeta=\frac{hf}{2\kB T},
  \label{eq:mb}
\end{equation}
with free parameters $f_0$ and $\Delta$, where $f$ is the resonance frequency of the
resonator. Equation~\eqref{eq:mb} is the low-temperature approximation ($\kB T,hf\ll\Delta$)
of the MB conductivity; its full form is needed because $\zeta$ runs from about $0.05$ to $3$
over our frequencies and temperatures. For the fitted gaps and the measured frequencies it
reproduces the suppression obtained by numerical integration of the MB conductivity with
the BCS temperature dependence of the gap to within 2\% between 0.2 and 0.6\,K, which
changes the fitted gaps by less than 0.5\% (Supplementary Note~6).

Frequency uncertainties were floored at 100\,kHz (A--C) and 50\,kHz (D--F). The floor
exceeds the circle-fit uncertainty of every point, so all points of a film carry the same
weight, and it cancels in the model comparison. For each film the $\chi^2$ of its
resonators are summed and the two models compared by the Akaike information criterion,
$\mathrm{AIC}=N\ln(\chi^2/N)+2k$, with $N$ the total number of points and $k$ the total
number of free parameters (3 or 2 per resonator). The low-temperature slope $b$ is obtained
from the baseline-referenced suppression of Eq.~\eqref{eq:theta} as the logarithmic slope
for $T\le0.4$\,K, using only points whose suppression exceeds twice the propagated
frequency uncertainty; its quoted uncertainty is statistical.

\subsection*{Restricted-range refits}
To test the low-temperature slope without referencing the suppression to a measured base
point, the power law $u=A\,(T/1\,\mathrm{K})^{b}$ was fitted to the signed frequencies
$f(T)=f_0[1-\alpha+\alpha/(1-u)]^{-1/2}$ of each resonator, with $f_0$, $A$ and $b$ free and
all points of the window retained, including those of low signal. The windows end at 0.30,
0.35 or 0.40\,K and start at the base temperature, at 0.10\,K or at 0.15\,K, and contain four
to eight temperatures. The points are weighted equally, and parameter uncertainties are
scaled to the residuals. The uncertainty of a film average is estimated by a jackknife in
which each temperature point is removed from all resonators of the film in turn, since the
resonators of a film share their temperature points. In the same windows we fitted a
small-gap exponential $u=B\,e^{-\Delta_{\mathrm{eff}}/\kB T}$, Eq.~\eqref{eq:mb} with a free
gap, and Eq.~\eqref{eq:mb} with $\Delta=1.764\,\kB\Tch$. The local logarithmic slope of
Supplementary Fig.~5 is evaluated between neighboring temperatures from the suppression
referenced to the fitted $f_0$ of the window ending at 0.30\,K. The effect of referencing the
suppression to a finite base temperature instead is estimated in Supplementary Note~7.

%==============================================================================
\section*{Data availability}
The data supporting the findings of this study are available from the corresponding author
upon reasonable request.

\section*{Code availability}
The analysis code used in this study is available from the corresponding author upon
reasonable request.

\section*{Acknowledgements}
This research was supported by the Israel Science Foundation (ISF), grant number 2225/26, the
Ministry of Science and Technology (MOST), and the Technion's Helen Diller Quantum Center.
We thank Debdip Guchait for assistance with the scanning electron microscopy.

\section*{Author contributions}
A.K. fabricated the samples, performed the measurements and analyzed the data. S.H.-G.
conceived and supervised the project. Both authors wrote the manuscript.

\section*{Competing interests}
The authors declare no competing interests.

%==============================================================================

\clearpage
\newgeometry{margin=0.9in}
\setstretch{1}\normalsize\selectfont
\setcounter{page}{1}
\renewcommand{\thepage}{S\arabic{page}}
\setcounter{figure}{0}
\setcounter{table}{0}
\setcounter{equation}{0}
\setcounter{section}{0}
\renewcommand{\figurename}{Supplementary Figure}
\renewcommand{\tablename}{Supplementary Table}
\renewcommand{\theequation}{S\arabic{equation}}
\renewcommand{\refname}{Supplementary References}
\makeatletter
\def\theHfigure{S\arabic{figure}}
\def\theHtable{S\arabic{table}}
\def\theHequation{S\arabic{equation}}
\def\theHsection{S\arabic{section}}
\renewcommand{\@seccntformat}[1]{}
\makeatother
\newcounter{snote}
\newcommand{\snote}[1]{\refstepcounter{snote}\section{Supplementary Note \thesnote: #1}}
\title{\bf Supplementary Information\\[4pt]
\large Microwave calibration and temperature response of granular aluminum grown on
room-temperature and cooled substrates}
\author{Aron Klevansky and Shay Hacohen-Gourgy\\[2pt]
{\small Department of Physics, Technion -- Israel Institute of Technology, Haifa 3200003, Israel}}
\date{}
\date{}
\maketitle

%==============================================================================
\snote{Transmission electron microscopy}
\label{sec:sTEM}

Cross-sections of two films were imaged by transmission electron microscopy (TEM):
sample C of the main text (room-temperature deposition, 22\,nm), and a low-resistivity
cooled-substrate film (150\,nm, $\Tc=3.02$\,K) that is not one of the six resonator
films. The resistivity of this film is about $270\,\mu\Omega$\,cm; its Hall bar was not
measured by SEM, so this value uses a width of $7.5\,\mu$m, typical of the wet-etched Hall
bars (Supplementary Table~1). Dark-field images were analyzed by thresholding and watershed segmentation to
obtain the grain-size distributions of Supplementary Fig.~\ref{fig:tem}. The mean grain
diameter is $2.9$\,nm for sample C (15 grains; the film is thin and the statistics are
limited) and $2.8$\,nm for the cooled film (401 grains). Elemental line scans
(Supplementary Fig.~\ref{fig:scan}) show a surface oxide of about 5\,nm on both films and
no resolvable oxide layer at the silicon interface.

\begin{figure}[h]
  \centering
  \begin{minipage}{0.30\textwidth}\centering
    \includegraphics[width=\linewidth]{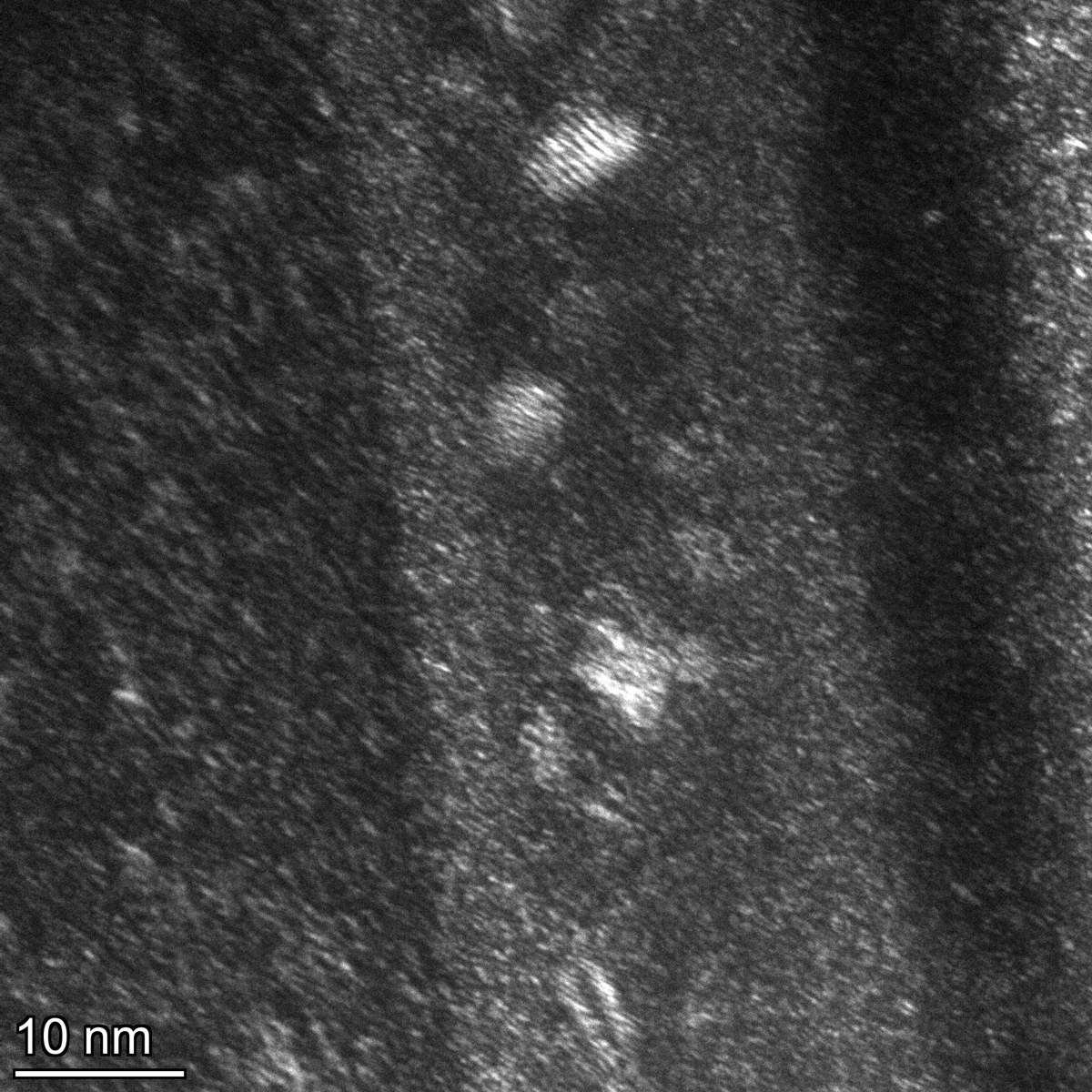}\\[-1pt]{\small (a)}
  \end{minipage}\hfill
  \begin{minipage}{0.66\textwidth}\centering
    \includegraphics[width=0.78\linewidth]{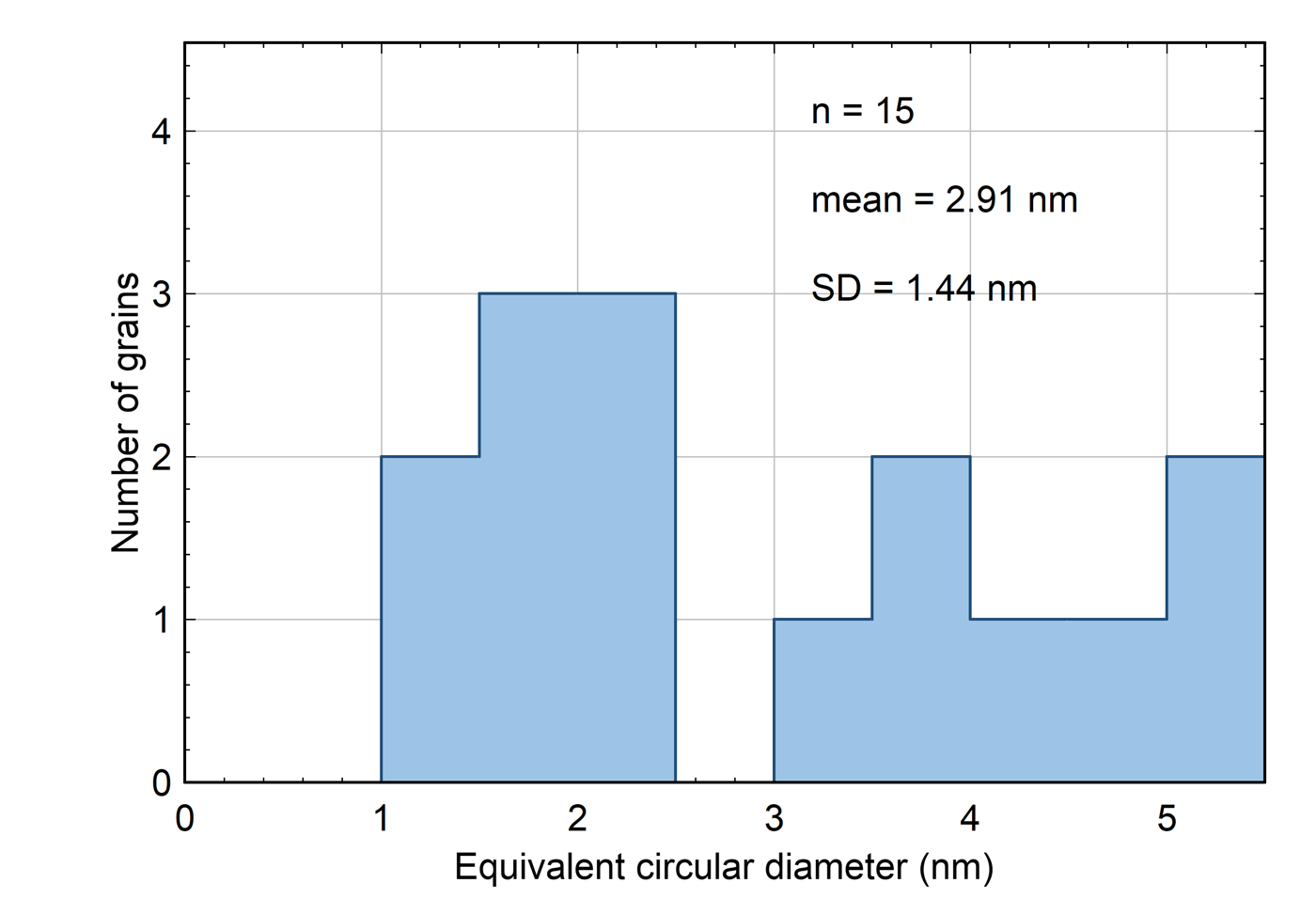}\\[-1pt]{\small (b)}
  \end{minipage}\\[6pt]
  \begin{minipage}{0.30\textwidth}\centering
    \includegraphics[width=\linewidth]{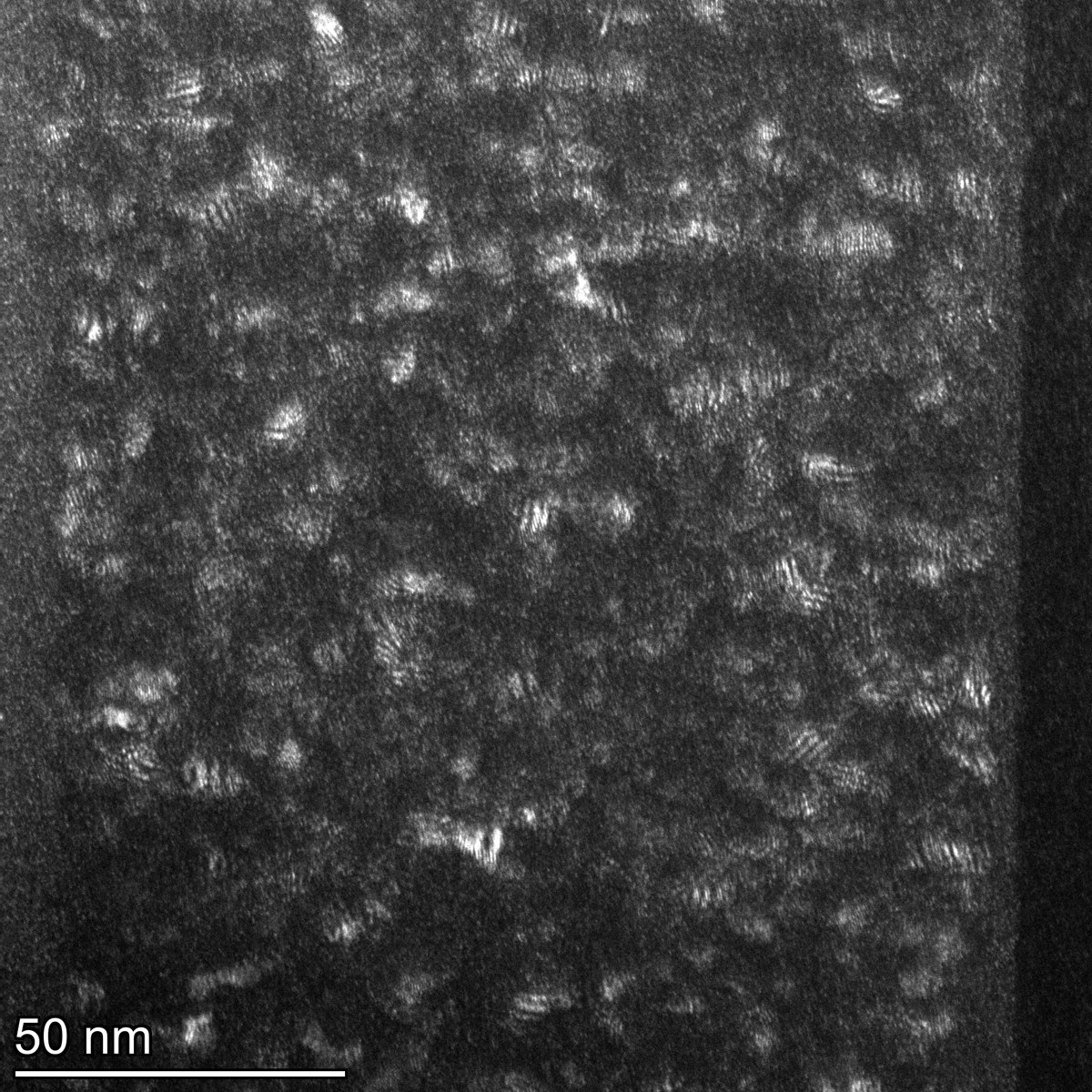}\\[-1pt]{\small (c)}
  \end{minipage}\hfill
  \begin{minipage}{0.66\textwidth}\centering
    \includegraphics[width=0.78\linewidth]{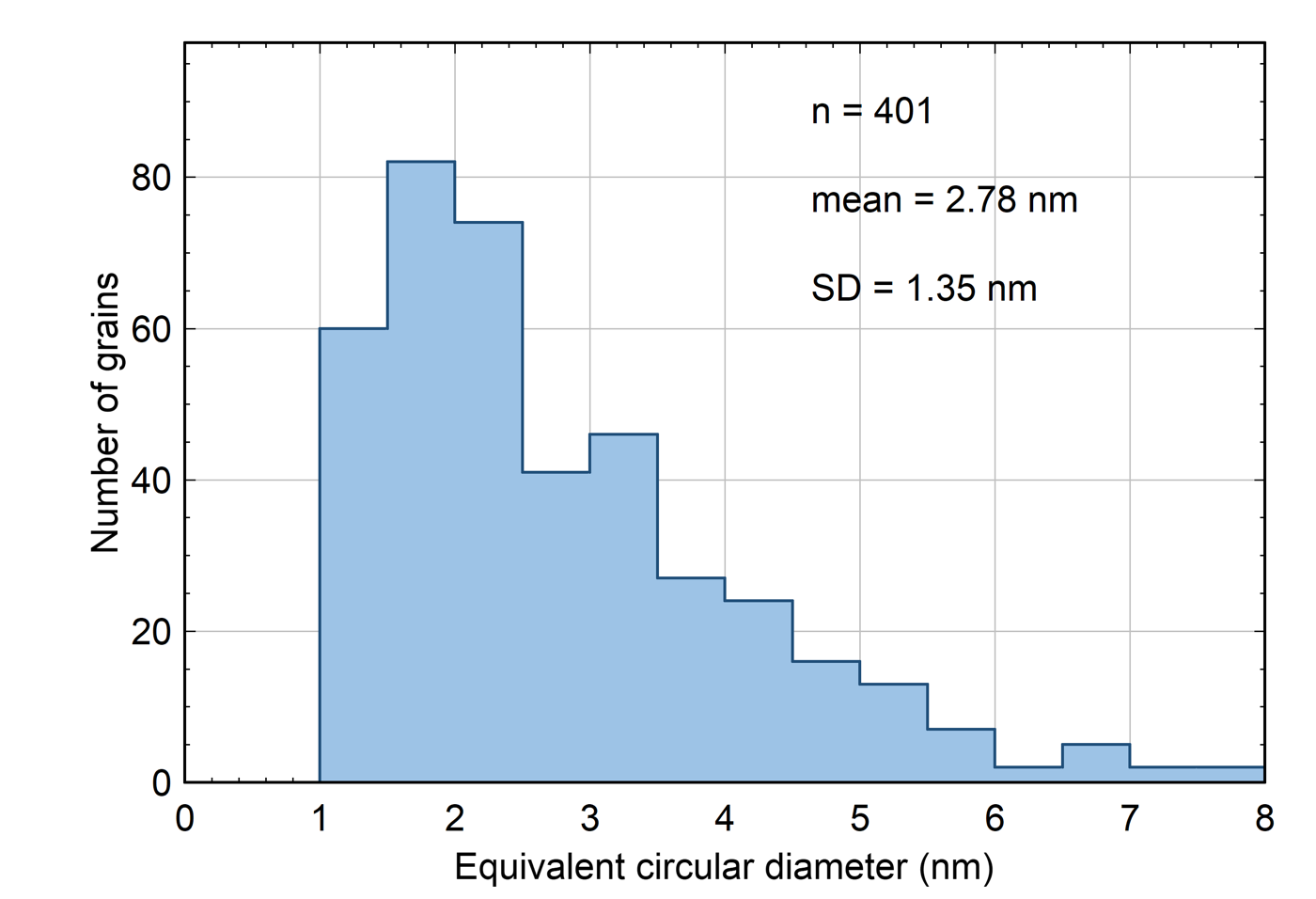}\\[-1pt]{\small (d)}
  \end{minipage}
  \caption{\textbf{Dark-field TEM and grain-size distributions.} (a), (b) Sample C
  (room-temperature deposition). (c), (d) Low-resistivity cooled-substrate film.}
  \label{fig:tem}
\end{figure}

\begin{figure}[h]
  \centering
  \begin{minipage}{0.48\textwidth}\centering
    \includegraphics[width=\linewidth]{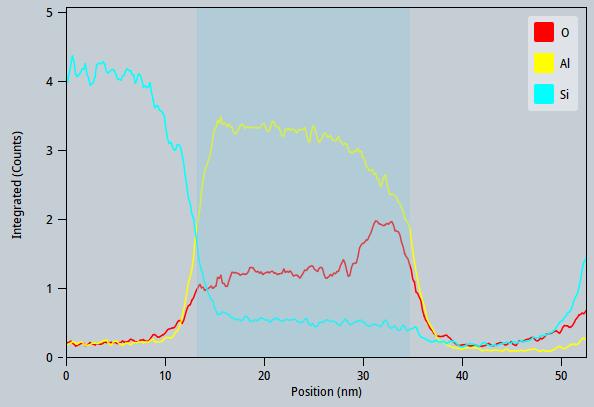}\\[-1pt]{\small (a)}
  \end{minipage}\hfill
  \begin{minipage}{0.48\textwidth}\centering
    \includegraphics[width=\linewidth]{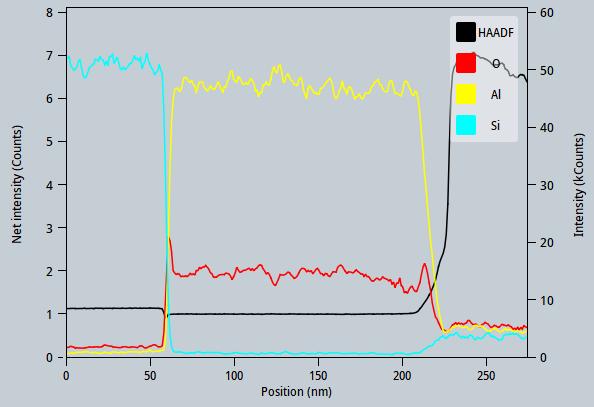}\\[-1pt]{\small (b)}
  \end{minipage}
  \caption{\textbf{Elemental line scans.} Elemental counts along a line through the film
  thickness. (a) Sample C. (b) Low-resistivity cooled-substrate film.}
  \label{fig:scan}
\end{figure}

%==============================================================================
\snote{Dimensions}
\label{sec:sdim}

\begin{figure}[h]
  \centering
  \includegraphics[width=\textwidth]{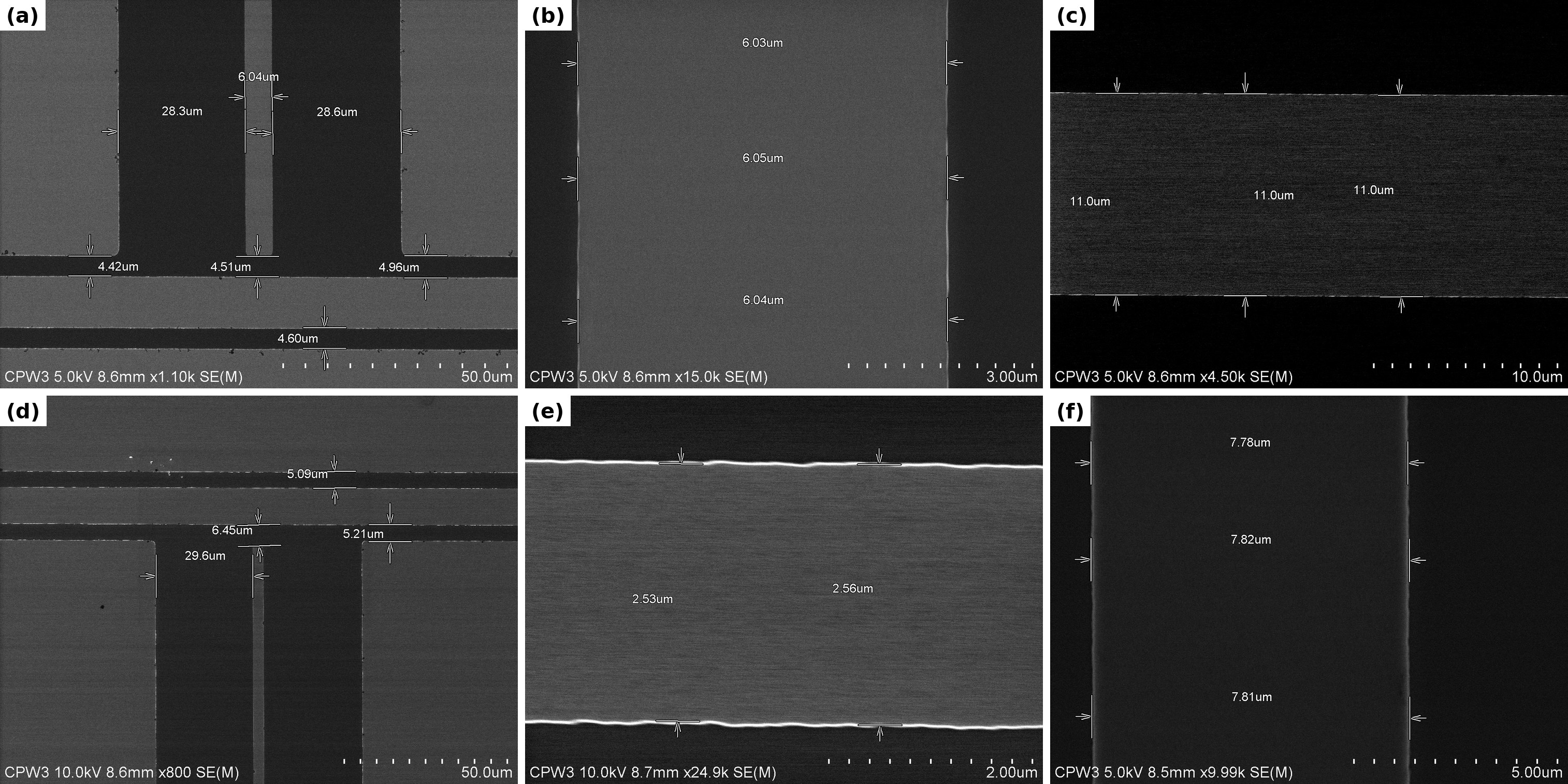}
  \caption{\textbf{SEM micrographs with the measured dimensions marked.} Top row, lift-off
  (sample C): (a) coupled end of a resonator with the feedline below it, (b) center strip,
  (c) Hall bar. Bottom row, wet etch: (d) coupled end of a resonator of sample F, (e) center
  strip of sample D, (f) Hall bar of sample D. The drawn dimensions are $5\,\mu$m (strip),
  $30\,\mu$m (gap), $10\,\mu$m (Hall bar), and $6\,\mu$m (distance from the strip end to
  the feedline).}
  \label{fig:sem}
\end{figure}

The widths of all six Hall bars and of the resonator center strips of all six chips were
measured by scanning electron microscopy; the values are listed in Table~1 of the main
text. Supplementary Fig.~\ref{fig:sem} shows representative micrographs of structures
patterned by lift-off and by wet etching, and Supplementary Table~\ref{tab:sem} summarizes
all readings. Each structure was measured at several positions and magnifications. The
standard deviation of the strip-width readings on one chip is $0.04$--$0.15\,\mu$m. The
strip width used in the analysis is the mean of all readings of that chip, and the
Hall-bar width is the mean rounded to $0.1\,\mu$m; we take $\pm0.1\,\mu$m as the
uncertainty of both. The gaps and the distances to the feedline were read from overview
images at low magnification and are accurate to about $0.5\,\mu$m. The feedline is
$11.1$--$11.2\,\mu$m wide with gaps of $4.4$--$5.2\,\mu$m (drawn: 10 and $6\,\mu$m), which
corresponds to a characteristic impedance of $46$--$47\,\Omega$. Using this value instead
of $50\,\Omega$ in the coupling correction would change $\Lmw$ by less than 0.2\%.

\begin{table}[h]
  \centering
  \caption{\textbf{SEM readings in $\mu$m.} $n$: number of readings of the center-strip
  width; ``range'': smallest and largest reading; ``used'': value used in the analysis.
  The gap to the ground plane and the distance from the open end of the strip to the
  feedline were read from overview images. In the analysis the gap is $28.5\,\mu$m for
  A--C and $30\,\mu$m for D--F.}
  \label{tab:sem}
  \small
  \begin{tabular}{c c c c c c c c}
    \toprule
     & \multicolumn{3}{c}{Center strip} & \multicolumn{2}{c}{Hall bar} & Gap & End to feedline \\
    Sample & $n$ & range & used & range & used & & \\
    \midrule
    A & 13 & 6.56--6.86 & 6.65 & 11.5--11.6 & 11.5 & 28.6--28.7 & 3.7 \\
    B & 7 & 6.12--6.44 & 6.29 & 11.1--11.2 & 11.2 & 28.2--28.6 & 5.0 \\
    C & 9 & 5.88--6.05 & 5.99 & 11.0 & 11.0 & 28.3--28.6 & 4.5 \\
    D & 8 & 2.43--2.71 & 2.56 & 7.43--7.94 & 7.8 & 29.8--31.9 & 7.1 \\
    E & 8 & 2.47--2.93 & 2.68 & 7.64--7.81 & 7.8 & 30.8 & -- \\
    F & 11 & 3.13--3.24 & 3.18 & 7.34--7.51 & 7.4 & 29.6 & 6.4--6.5 \\
    \bottomrule
  \end{tabular}
\end{table}

%==============================================================================
\snote{Choice of the transition temperature}
\label{sec:sTc}

Supplementary Table~\ref{tab:tc} lists the 10\%, 50\% and 90\% points of the logistic fits
to the resistive transitions, the transport estimate $\Ltr$ that follows from each, and the
resulting ratio to the resonator value. The main text uses the midpoint $T_{c,50}$. The
spans of the ratio in the last three columns describe the sensitivity to this convention;
they are not confidence intervals. The statement in the main text that the two
determinations agree within 8\% applies specifically to the midpoint prescription. The
entries of this table are rounded slightly differently from Table~1 of the main text.

\begin{table}[h]
  \centering
  \caption{\textbf{Sensitivity of the transport estimate to the choice of $\Tc$.} $\Ltr$ in
  nH/$\square$, evaluated with the midpoint ($T_{50}$, as in the main text) and with the
  10\% and 90\% points of the fitted transition; $\Lmw$ is the resonator value.}
  \label{tab:tc}
  \small\setlength{\tabcolsep}{4.5pt}
  \begin{tabular}{c c c c c c c c c c c}
    \toprule
    & & & & \multicolumn{3}{c}{$\Ltr$} & & \multicolumn{3}{c}{$\Lmw/\Ltr$} \\
    \cmidrule(lr){5-7}\cmidrule(lr){9-11}
    Sample & $T_{10}$ (K) & $T_{50}$ (K) & $T_{90}$ (K) & $T_{10}$ & $T_{50}$ & $T_{90}$ &
    $\Lmw$ & $T_{10}$ & $T_{50}$ & $T_{90}$ \\
    \midrule
    A & 2.16 & 2.21 & 2.27 & 0.329 & 0.320 & 0.312 & 0.312 & 0.947 & 0.973 & 0.998 \\
    B & 2.02 & 2.11 & 2.19 & 0.715 & 0.685 & 0.658 & 0.738 & 1.033 & 1.078 & 1.122 \\
    C & 1.50 & 1.72 & 1.94 & 4.790 & 4.164 & 3.682 & 4.012 & 0.838 & 0.964 & 1.090 \\
    D & 1.57 & 1.76 & 1.94 & 2.204 & 1.971 & 1.783 & 2.062 & 0.936 & 1.046 & 1.157 \\
    E & 1.63 & 1.78 & 1.92 & 1.459 & 1.340 & 1.239 & 1.375 & 0.942 & 1.026 & 1.109 \\
    F & 2.30 & 2.36 & 2.42 & 0.298 & 0.291 & 0.284 & 0.285 & 0.957 & 0.980 & 1.004 \\
    \bottomrule
  \end{tabular}
\end{table}

%==============================================================================
\snote{Resonator measurements}
\label{sec:sres}

Supplementary Table~\ref{tab:power} lists the output power of the network analyzer used for
each film. The attenuation of the input line was not calibrated, so the power at the chip
and the photon number are not known; the internal quality factors quoted in the main text
are therefore not single-photon values.

\begin{figure}[h]
  \centering
  \includegraphics[width=\textwidth]{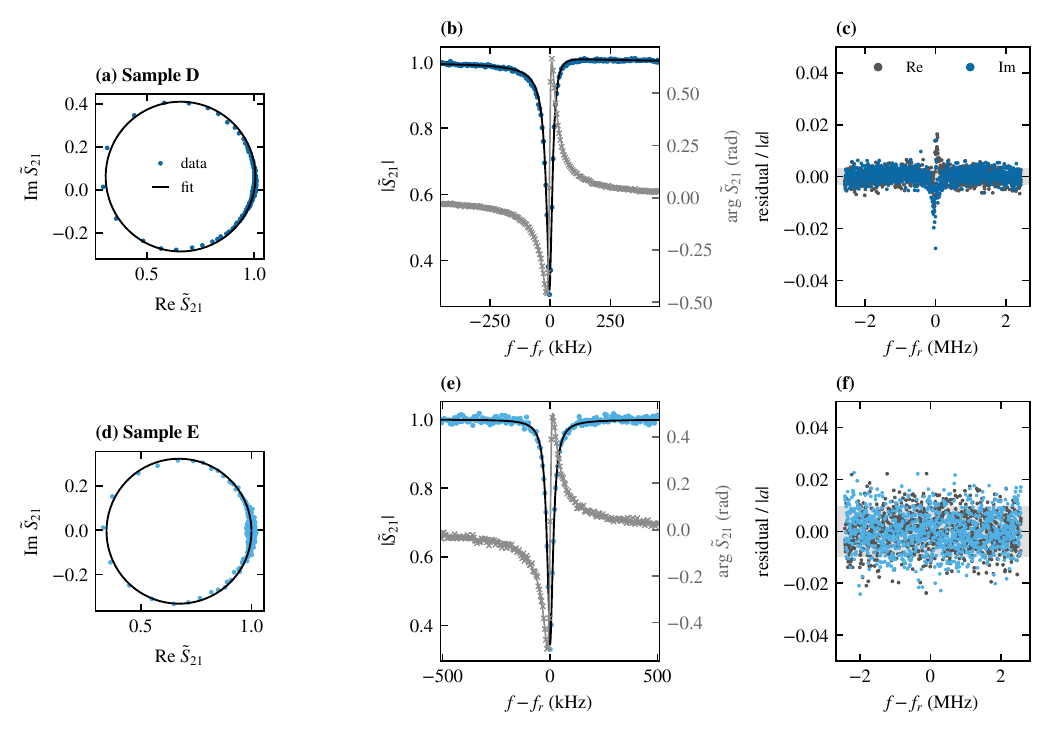}
  \caption{\textbf{Representative resonator fits.} Complex transmission of one resonator of
  (a)--(c) sample D ($f_r=1.7335725$\,GHz, 11.8\,mK, $-60$\,dBm) and (d)--(f) sample E
  ($f_r=2.0239293$\,GHz, 73.9\,mK, $-70$\,dBm), with the fit of Eq.~(S1) over the whole
  sweep (5\,MHz, 1001 points, 5\,kHz steps, IF bandwidth 10\,Hz). (a), (d) Transmission
  normalized by the fitted background, $\tilde S_{21}=S_{21}/[a(1+k(f-f_c)/f_c)e^{i\alpha}
  e^{-2\pi i(f-f_c)\tau}]$, in the complex plane. (b), (e) Magnitude (left axis) and phase
  (right axis, gray) within $\pm12$ linewidths. (c), (f) Real and imaginary parts of the
  residual $S_{21}-S_{21}^{\mathrm{fit}}$ over the whole sweep, relative to $|a|$; gray band:
  $\pm1\sigma$ point-to-point noise off resonance. Fitted values, with uncertainties scaled to
  the residuals: D, $f_r$ to $\pm50$\,Hz, $Q_l=45\,860\pm120$, $|Q_c|=65\,730\pm120$,
  $\phi=-10.2\pm0.1^{\circ}$, $Q_i=(1.464\pm0.009)\times10^{5}$; E, $f_r$ to $\pm130$\,Hz,
  $Q_l=47\,670\pm300$, $|Q_c|=72\,820\pm320$, $\phi=0.8\pm0.3^{\circ}$,
  $Q_i=(1.380\pm0.018)\times10^{5}$. The residuals are comparable to the off-resonance
  noise (rms $3.0\times10^{-3}$ and $7.3\times10^{-3}$ of $|a|$), except for a few points on
  resonance in D, where about eight points fall within the linewidth.}
  \label{fig:circle}
\end{figure}

Each base-temperature sweep (spans of 5--40\,MHz with 1001 points, IF bandwidth 10\,Hz) was
fitted by least squares in the complex plane to the notch-type resonator model\cite{s-probst}
\begin{equation}
  S_{21}(f)=a\left(1+k\,\frac{f-f_c}{f_c}\right)e^{i\alpha}e^{-2\pi i(f-f_c)\tau}
  \left[1-\frac{(Q_l/|Q_c|)\,e^{i\phi}}{1+2iQ_l(f/f_r-1)}\right],
\end{equation}
with the background amplitude $a$, its linear slope $k$, phase $\alpha$ and residual delay
$\tau$ ($f_c$: center of the sweep), the resonance frequency $f_r$, the loaded quality factor
$Q_l$, $|Q_c|$ and the asymmetry angle $\phi$ as free parameters. The coupling quality factor
is $Q_c=1/\mathrm{Re}(Q_c^{-1})=|Q_c|/\cos\phi$, and $Q_i^{-1}=Q_l^{-1}-\mathrm{Re}(Q_c^{-1})$.
Parameter uncertainties are scaled to the residuals. The sweeps contain between two and 40
points per linewidth for A--E (about 200--600 for F). Restricting the fit to $\pm15$
linewidths around $f_r$ changes $Q_c$ by at most 3\% and $Q_i$ by at most 2\% for D--F, 6\%
for C, and 11--15\% for the sparsely sampled resonators of A and the strongly overcoupled
resonators of B, for which $Q_i\gg Q_c$ is poorly constrained. These fits replace the
circle fits from which the quality factors were originally taken: with few points across the
line, the circle fits underestimated the depth of the resonance, and their parameters leave
residuals 1.1 to 170 times larger than the present fits for every resonator. The resonance
frequencies of the two fits agree within $4\times10^{-5}$, except for three broad resonances
of F that extend beyond the sweep ($5\times10^{-4}$); the frequencies used in Eq.~(2) of the
main text are those of the circle fits. Two sweeps of A that do not resolve the line shape,
and one resonator of D whose resonance is too shallow ($Q_c\approx3\times10^{7}$), are
excluded. Supplementary Fig.~\ref{fig:circle} shows two representative fits.

Supplementary Table~\ref{tab:coupling} gives, for each chip, the quality factors and the
coupling capacitance $C_c$ derived from them with Eq.~(6) of the main text, together with the
resulting frequency pull and its effect on the fitted sheet inductance. Compared with the
coupling capacitances obtained from the original circle fits (1.90, 1.95, 1.84, 1.62, 1.09
and 0.97\,fF for A--F), $\Lmw$ changes by $+0.19$, $+0.03$, $+0.14$, $+0.13$, $+0.12$ and
$-0.46\%$.

\begin{table}[h]
  \centering
  \caption{\textbf{Coupling of the resonators to the feedline.} $Z_r$: characteristic
  impedance of the resonator line. $Q_c$: median and range of the coupling quality factors
  of the resonators of a chip; $Q_i$: range of the internal quality factors at the applied
  readout power, from the fits described in the text. $C_c$: median coupling capacitance,
  with the spread between resonators.
  $\delta f/f$: range of the frequency pull over the eight resonator lengths. Last columns:
  fitted $\Lmw$ in nH/$\square$ without and with $C_c$.}
  \label{tab:coupling}
  \small\setlength{\tabcolsep}{4pt}
  \begin{tabular}{c c c c c c c c c}
    \toprule
    Sample & $Z_r$ (k$\Omega$) & $Q_c$ ($10^{4}$) & $Q_i$ ($10^{4}$) & $C_c$ (fF) &
    $\delta f/f$ (\%) & $\Lmw$, no $C_c$ & $\Lmw$, with $C_c$ & Change \\
    \midrule
    A & 0.71 & 2.2 (1.2--12)  & 9.2--34    & $1.8\pm0.6$ & $-1.3$ to $-1.7$ & 0.321 & 0.312 & $-2.8\%$ \\
    B & 1.12 & 2.5 (1.3--6.9) & 82--224    & $1.9\pm0.4$ & $-1.6$ to $-2.2$ & 0.766 & 0.738 & $-3.7\%$ \\
    C & 2.69 & 5.7 (4.1--9.3) & 28--44     & $1.8\pm0.1$ & $-1.5$ to $-2.0$ & 4.154 & 4.012 & $-3.4\%$ \\
    D & 3.26 & 9.0 (6.7--36)  & 4.7--23    & $1.6\pm0.2$ & $-1.4$ to $-1.9$ & 2.131 & 2.062 & $-3.2\%$ \\
    E & 2.59 & 14 (7.2--25)   & 12--18     & $1.0\pm0.1$ & $-0.9$ to $-1.2$ & 1.404 & 1.375 & $-2.1\%$ \\
    F & 1.07 & 5.5 (2.1--7.1) & 0.18--0.30 & $1.2\pm0.2$ & $-1.0$ to $-1.4$ & 0.292 & 0.285 & $-2.3\%$ \\
    \bottomrule
  \end{tabular}
\end{table}

\begin{table}[h]
  \centering
  \caption{\textbf{Network-analyzer output power used for the resonators of each film.}
  Films with the smallest inductance (A and F) have broader resonances and required more
  power to be resolved above the noise.}
  \label{tab:power}
  \begin{tabular}{c c l}
    \toprule
    Sample & Power (dBm) & Exception \\
    \midrule
    A & $-40$ & one resonator at $-30$\,dBm \\
    B & $-60$ & \\
    C & $-70$ & \\
    D & $-60$ & one resonator at $-40$\,dBm \\
    E & $-70$ & \\
    F & $-50$ & \\
    \bottomrule
  \end{tabular}
\end{table}

%==============================================================================
\snote{Fits to the temperature dependence}
\label{sec:sfits}

Temperature sweeps were analyzed for seven resonators of samples A and D and eight of the
other films, with 28 temperatures each. Each resonator was fitted separately with the
global power law $1-\Theta(T)/\Theta(0)=A\,(T/1\,\mathrm{K})^{p}$ (free parameters $f_0$,
$A$, $p$) and with the activated Mattis--Bardeen (MB) form, Eq.~(8) of the main text (free
parameters $f_0$, $\Delta$), with the kinetic-inductance fraction $\alpha$ fixed and the
zero-temperature frequency $f_0$ fitted rather than taken from the base-temperature point.
Frequency uncertainties were floored at 100\,kHz for samples A--C and 50\,kHz for D--F; the
floor exceeds the circle-fit uncertainty of every point, so all points of a film are
weighted equally. The reduced $\chi^2$ and the AIC of a film are formed from the $\chi^2$
summed over its resonators, with $N$ the total number of points and $k$ the total number of
free parameters (3 or 2 per resonator). Because all points share the same $\sigma$, the
floor sets the scale of $\chi^2_\nu$ but cancels in $\Delta$AIC. The global exponent $p$ and
the low-temperature slope $b$ describe different aspects of the data, and $\Delta$AIC
compares the global fits only; it is not a test of $b$.

Supplementary Table~\ref{tab:fitsfull} gives the film averages of the fitted parameters. If
the commonly quoted approximation
$\delta f/f=-(\alpha/2)\sqrt{\pi\Delta/2\kB T}\,e^{-\Delta/\kB T}$, which is not a limit of
Eq.~(8) of the main text, is fitted instead, the gaps are $4.10$, $3.91$, $3.21$, $2.97$,
$3.01$ and $4.11$\,K for A--F and $\Delta$AIC lies between $-107$ and $-619$; the
conclusions are unchanged. All fits use the measured frequencies of the sweeps. The stiffness plotted in the main text uses the measured
base-temperature frequency $f_{\mathrm{b}}$ of each resonator as reference [Eq.~(7) of the
main text], so it does not depend on either fit. The low-temperature slope $b$ is the slope
of $\ln[1-\Theta(T)/\Theta(\Tb)]$ against $\ln T$ for $T\le0.4$\,K, using only points whose
suppression exceeds twice the propagated frequency uncertainty; its uncertainty is the
statistical uncertainty of this fit. The column $q_{\mathrm{MB}}$ gives the ratio
$\Lmw/\Ltr$ obtained when the fitted gap $\Delta_{\mathrm{MB}}$ replaces $1.764\,\kB\Tch$ in
Eq.~(1) of the main text, $q_{\mathrm{MB}}=(\Lmw/\Ltr)\,\Delta_{\mathrm{MB}}/1.764\,\kB\Tch$;
it is a sensitivity check, not an improved calibration. The last column gives the largest
upward frequency shift relative to the base-temperature value (see the main text and
ref.~\citen{s-winkel}).

\begin{table}[h]
  \centering
  \caption{\textbf{Film-averaged fit results, with the activated MB form.}
  $T_0=A^{-1/p}$\,K. $\Delta$AIC $=\mathrm{AIC}_{\mathrm{PL}}-\mathrm{AIC}_{\mathrm{MB}}$ for
  the global fits; negative values favor the power law. $q_{\mathrm{MB}}$: $\Lmw/\Ltr$ with
  the fitted gap in Eq.~(1) of the main text. Upturn: range over the resonators of the
  maximum upward shift of the resonance frequency, in parts per million.}
  \label{tab:fitsfull}
  \footnotesize\setlength{\tabcolsep}{3.5pt}
  \begin{tabular}{c c c c c c c c c r c c}
    \toprule
    Sample & $\alpha$ & $\Delta_{\mathrm{MB}}/\kB$ (K) & $A$ & $p$ & $b$ & $T_0$ (K) &
    $\chi^2_{\nu,\mathrm{PL}}$ & $\chi^2_{\nu,\mathrm{MB}}$ & $\Delta$AIC & $q_{\mathrm{MB}}$ & Upturn (ppm) \\
    \midrule
    A & 0.9755 & 3.95 & 0.159 & 7.33 & --            & 1.29 & 1.58 & 2.07  & $-47$  & 0.987 & 4--7 \\
    B & 0.9901 & 3.80 & 0.174 & 6.97 & --            & 1.29 & 1.02 & 1.36  & $-56$  & 1.100 & 3--7 \\
    C & 0.9982 & 3.21 & 0.213 & 5.29 & $3.32\pm0.11$ & 1.34 & 0.56 & 9.42  & $-626$ & 1.019 & 0--11 \\
    D & 0.9989 & 3.00 & 0.206 & 4.52 & $3.09\pm0.14$ & 1.42 & 3.29 & 140   & $-729$ & 1.011 & none \\
    E & 0.9983 & 3.03 & 0.211 & 4.70 & $3.48\pm0.11$ & 1.39 & 2.93 & 158   & $-886$ & 0.988 & none \\
    F & 0.9901 & 3.98 & 0.087 & 6.28 & --            & 1.48 & 1.85 & 19.6  & $-521$ & 0.936 & 22--39 \\
    \bottomrule
  \end{tabular}
\end{table}

%==============================================================================
\snote{Accuracy of the activated Mattis--Bardeen expression}
\label{sec:smb}

Equation~(8) of the main text is the low-temperature approximation of the MB
conductivity\cite{s-mb,s-zmuidzinas}. To check it in our parameter range, we computed the
fractional change of $\sigma_2$ at fixed frequency,
\begin{equation}
  u_{\mathrm{num}}(T)=1-\frac{\sigma_2(T,\omega)}{\sigma_2(0,\omega)},\qquad
  \frac{\sigma_2}{\sigma_n}=\frac{1}{\hbar\omega}\int_{\Delta-\hbar\omega}^{\Delta}
  \frac{\left[1-2f(E+\hbar\omega)\right]\left(E^{2}+\Delta^{2}+\hbar\omega E\right)}
  {\sqrt{\Delta^{2}-E^{2}}\,\sqrt{(E+\hbar\omega)^{2}-\Delta^{2}}}\,dE ,
\end{equation}
with $f$ the Fermi function and $\Delta(T)$ obtained from the BCS gap equation with the
fitted zero-temperature gap, and compared it with Eq.~(8) evaluated with the same
zero-temperature gap. For the fitted gaps and representative resonance frequencies of each
film, Supplementary Table~\ref{tab:mbcheck} shows that the two agree within 2\% between 0.2
and 0.6\,K, the largest deviation occurring at the top of the sweep for the low-gap films.
Fitting Eq.~(8) to the numerically computed suppression on the 28-point temperature grid
of the measurement returns the input gap to within $0.25\%$. The approximation therefore
does not affect the gaps of Table~2 of the main text or the conclusions drawn from them.

\begin{table}[h]
  \centering
  \caption{\textbf{Ratio of Eq.~(8) of the main text to the numerically integrated MB
  suppression,} $u_{\mathrm{MB}}/u_{\mathrm{num}}$, for the film-averaged fitted gap and a
  representative resonance frequency $f$ of each film.}
  \label{tab:mbcheck}
  \small
  \begin{tabular}{c c c c c c c c}
    \toprule
    Sample & $\Delta_{\mathrm{MB}}/\kB$ (K) & $f$ (GHz) & 0.2\,K & 0.3\,K & 0.4\,K & 0.5\,K & 0.6\,K \\
    \midrule
    A & 3.95 & 6.0 & 1.006 & 1.006 & 1.006 & 1.005 & 1.001 \\
    B & 3.80 & 4.2 & 1.004 & 1.004 & 1.005 & 1.003 & 0.999 \\
    C & 3.21 & 1.8 & 1.003 & 1.004 & 1.003 & 0.999 & 0.988 \\
    D & 3.00 & 1.5 & 1.003 & 1.004 & 1.002 & 0.996 & 0.981 \\
    E & 3.03 & 2.0 & 1.003 & 1.004 & 1.003 & 0.996 & 0.983 \\
    F & 3.98 & 4.6 & 1.004 & 1.005 & 1.005 & 1.004 & 1.001 \\
    \bottomrule
  \end{tabular}
\end{table}

%==============================================================================
\snote{Low-temperature slope: fit window, resampling and base temperature}
\label{sec:sbias}

\begin{figure}[h]
  \centering
  \includegraphics[width=\textwidth]{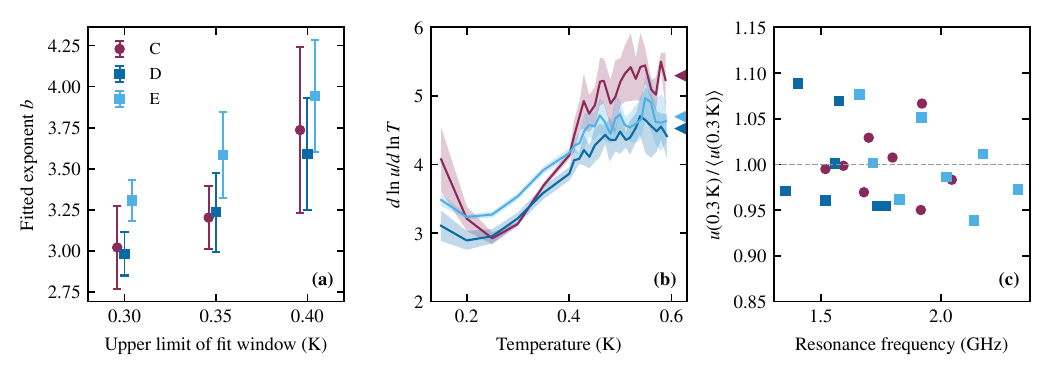}
  \caption{\textbf{Window dependence of the low-temperature response of C, D and E.}
  (a) Exponent $b$ of power-law fits to the signed frequencies with a free zero-temperature
  frequency, for windows from the base temperature to the indicated upper limit; film
  averages with jackknife uncertainties (points offset horizontally for clarity).
  (b) Local logarithmic slope $d\ln u/d\ln T$ between neighboring temperatures, with $u$
  referenced to the fitted $f_0$ of the window ending at 0.30\,K; line: mean over the
  resonators of a film; band: standard deviation; arrows: exponents $p$ of the global fits.
  (c) Suppression at 0.3\,K of each resonator, relative to the film average, versus its
  resonance frequency.}
  \label{fig:rean}
\end{figure}

\paragraph{Restricted-range refits.} The power law $u=A\,(T/1\,\mathrm{K})^{b}$ was fitted to
the signed frequencies of each resonator with $f_0$, $A$ and $b$ free, in windows from a
lower limit (the base temperature, 0.10\,K or 0.15\,K) to an upper limit of 0.30, 0.35 or
0.40\,K, retaining all points in the window (Methods of the main text). Supplementary
Table~\ref{tab:window} lists the film averages and Supplementary Fig.~\ref{fig:rean}
summarizes the results for C, D and E. In all three films the exponent increases by
0.6--0.7 between the windows ending at 0.30 and 0.40\,K, and by a further 0.1--0.2 when the
lower limit is raised. The jackknife uncertainties exceed the statistical fit errors by a
factor of four to eight, because removing the highest or lowest temperature of the window
shifts the exponent of a curve whose slope is not constant. A single power law up to 0.4\,K
leaves systematic residuals of 20--30\,kHz, three to eight times those up to 0.3\,K. In the
same windows, a small-gap exponential leaves residuals 2.5--5 times larger than the power
law in D and E, an activated law with a free gap residuals of 80--270\,kHz, and the
activated law with the weak-coupling gap residuals of 170--670\,kHz. The local logarithmic
slope [Supplementary Fig.~\ref{fig:rean}(b)] rises from about 3 at 0.2--0.3\,K to the global
exponents $p$ above 0.5\,K. Within a film, the suppression at 0.3\,K does not depend
significantly on the resonance frequency [Supplementary Fig.~\ref{fig:rean}(c)]: a
log-log regression gives $d\ln u/d\ln f=0.00\pm0.14$, $-0.23\pm0.23$ and $-0.21\pm0.13$ for C,
D and E, over frequency ranges of 1.52--2.05, 1.35--1.77 and 1.66--2.32\,GHz. For A, B and
F the same refits return exponents of 6--12 that depend strongly on the window, because the
frequency first rises below about 0.25\,K.

\begin{table}[h]
  \centering
  \caption{\textbf{Restricted-range refits with a free zero-temperature frequency.} Film
  averages of the exponent $b$ for windows from the lower limit $T_{\mathrm{min}}$ to the
  upper limit $T_{\mathrm{max}}$ (for $T_{\mathrm{min}}=\Tb$ with jackknife uncertainty;
  dash: fewer than five points). Rms residuals in kHz, averaged over the resonators, for the
  windows from $\Tb$: power law (PL), small-gap exponential (exp), Eq.~(8) of the main text
  with a free gap (MB) and with $\Delta=1.764\,\kB\Tch$ (MB$_{\mathrm{BCS}}$).
  $\Delta_{\mathrm{eff}}$: gap of the small-gap exponential.}
  \label{tab:window}
  \small\setlength{\tabcolsep}{4.5pt}
  \begin{tabular}{c c c c c r r r r c}
    \toprule
    & & \multicolumn{3}{c}{$b$ for $T_{\mathrm{min}}=$} & \multicolumn{4}{c}{rms residual (kHz)} & \\
    \cmidrule(lr){3-5}\cmidrule(lr){6-9}
    Film & $T_{\mathrm{max}}$ (K) & $\Tb$ & 0.10\,K & 0.15\,K & PL & exp & MB & MB$_{\mathrm{BCS}}$ & $\Delta_{\mathrm{eff}}/\kB$ (K) \\
    \midrule
    C & 0.30 & $3.02\pm0.25$ & 2.81 & --   & 7.6  & 8.0  & 84  & 173 & 0.77 \\
      & 0.35 & $3.20\pm0.19$ & 3.14 & 3.26 & 9.2  & 21.1 & 125 & 208 & 0.96 \\
      & 0.40 & $3.74\pm0.51$ & 3.78 & 3.96 & 24.6 & 47.3 & 168 & 206 & 1.31 \\
    \addlinespace
    D & 0.30 & $2.98\pm0.13$ & 3.00 & --   & 4.5  & 20.6 & 135 & 325 & 0.77 \\
      & 0.35 & $3.24\pm0.24$ & 3.29 & 3.42 & 13.0 & 39.6 & 198 & 473 & 0.98 \\
      & 0.40 & $3.59\pm0.34$ & 3.67 & 3.80 & 29.5 & 70.0 & 270 & 636 & 1.26 \\
    \addlinespace
    E & 0.30 & $3.31\pm0.12$ & 3.31 & --   & 3.3  & 17.4 & 123 & 316 & 0.86 \\
      & 0.35 & $3.58\pm0.26$ & 3.63 & 3.74 & 12.1 & 37.0 & 188 & 479 & 1.10 \\
      & 0.40 & $3.94\pm0.34$ & 4.00 & 4.11 & 27.4 & 67.6 & 265 & 665 & 1.39 \\
    \bottomrule
  \end{tabular}
\end{table}

\begin{figure}[h]
  \centering
  \includegraphics[width=0.5\textwidth]{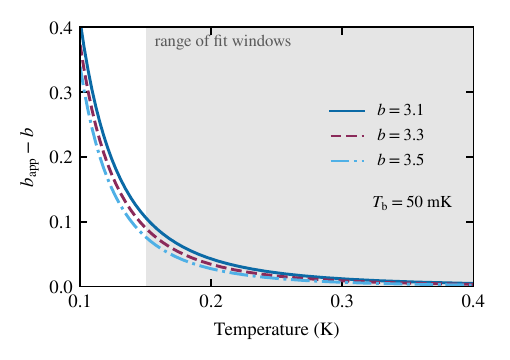}
  \caption{\textbf{Bias of the local slope from the finite base temperature.}
  $b_{\mathrm{app}}-b$ from Eq.~(S4) for an ideal power law and $\Tb=50$\,mK. Shaded: the
  range of temperatures covered by the fits of $b$ for C, D and E.}
  \label{fig:bias}
\end{figure}

\paragraph{Finite base temperature.} Because the suppression displayed in Fig.~4 of the
main text is referenced to a finite base temperature, its
logarithmic slope need not equal the exponent of an intrinsic power law. We therefore
distinguish the baseline-referenced slopes $b$ from an asymptotic exponent. If the
intrinsic suppression obeyed $u(T)=1-\Theta(T)/\Theta(0)=A\,(T/1\,\mathrm{K})^{b}$, the
baseline-referenced suppression would be
\begin{equation}
  s(T)=1-\frac{\Theta(T)}{\Theta(\Tb)}
  =\frac{A\left[(T/1\,\mathrm{K})^{b}-(\Tb/1\,\mathrm{K})^{b}\right]}{1-A\,(\Tb/1\,\mathrm{K})^{b}},
\end{equation}
with local logarithmic slope
\begin{equation}
  b_{\mathrm{app}}(T)=\frac{d\ln s}{d\ln T}=\frac{b}{1-(\Tb/T)^{b}}>b ,
\end{equation}
independent of the amplitude $A$. Baseline subtraction therefore biases a log-log slope
upward even for an ideal power law without noise; the refits above avoid this bias by
fitting $f_0$. For $\Tb=50$\,mK (62\,mK for E) the local bias is
$0.08$--$0.11$ at 0.15\,K and $0.013$--$0.021$ at 0.25\,K for $b=3.1$--$3.5$ (Supplementary
Fig.~\ref{fig:bias}). An unweighted log-log fit of $s(T)$ at evenly spaced temperatures
between a lower limit of 0.15--0.25\,K and 0.4\,K, as for the retained points of C, D and
E, returns a slope that exceeds $b$ by only 0.01--0.03, below the statistical uncertainties
of Table~2 of the main text. This estimate assumes an ideal power law; the actual bias of a
weighted fit depends on the points and weights, and it would be incorrect simply to
subtract it from the quoted slopes. The frequency rise at the lowest temperatures (main
text) acts in the same direction.

\begin{thebibliography}{99}\small
\bibitem{maleeva} Maleeva, N. \emph{et al.} Circuit quantum electrodynamics of granular
aluminum resonators. \emph{Nat. Commun.} \textbf{9}, 3889 (2018).
\bibitem{grunhaupt} Gr\"unhaupt, L. \emph{et al.} Granular aluminium as a superconducting
material for high-impedance quantum circuits. \emph{Nat. Mater.} \textbf{18}, 816 (2019).
\bibitem{kamenov} Kamenov, P. \emph{et al.} Granular aluminum meandered superinductors for
quantum circuits. \emph{Phys. Rev. Appl.} \textbf{13}, 054051 (2020).
\bibitem{janik} Jan\'{\i}k, M. \emph{et al.} Strong charge-photon coupling in planar
germanium enabled by granular aluminium superinductors. \emph{Nat. Commun.} \textbf{16},
2103 (2025).
\bibitem{mb} Mattis, D. C. \& Bardeen, J. Theory of the anomalous skin effect in normal and
superconducting metals. \emph{Phys. Rev.} \textbf{111}, 412 (1958).
\bibitem{ab} Ambegaokar, V. \& Baratoff, A. Tunneling between superconductors. \emph{Phys.
Rev. Lett.} \textbf{10}, 486 (1963); erratum \textbf{11}, 104 (1963).
\bibitem{cohen} Cohen, R. W. \& Abeles, B. Superconductivity in granular aluminum films.
\emph{Phys. Rev.} \textbf{168}, 444 (1968).
\bibitem{deutscher73} Deutscher, G., Fenichel, H., Gershenson, M., Gr\"unbaum, E. \&
Ovadyahu, Z. Transition to localization in granular aluminum films. \emph{J. Low Temp.
Phys.} \textbf{10}, 231 (1973).
\bibitem{khvalyuk} Khvalyuk, A. V. \emph{et al.} Near-power-law temperature dependence of
the superfluid stiffness in strongly disordered superconductors. \emph{Phys. Rev. B}
\textbf{109}, 144501 (2024).
\bibitem{rotzinger} Rotzinger, H. \emph{et al.} Aluminium-oxide wires for superconducting
high kinetic inductance circuits. \emph{Supercond. Sci. Technol.} \textbf{30}, 025002
(2017).
\bibitem{zhang} Zhang, W. \emph{et al.} Microresonators fabricated from
high-kinetic-inductance aluminum films. \emph{Phys. Rev. Appl.} \textbf{11}, 011003 (2019).
\bibitem{levybertrand} Levy-Bertrand, F. \emph{et al.} Electrodynamics of granular aluminum
from superconductor to insulator: observation of collective superconducting modes.
\emph{Phys. Rev. B} \textbf{99}, 094506 (2019).
\bibitem{ramos} Ramos, K. J. \emph{et al.} Microwave characterization of superconducting
coplanar resonators made out of granular aluminium. Preprint at
\url{https://arxiv.org/abs/2508.03873} (2025).
\bibitem{moshe20} Glezer Moshe, A., Farber, E. \& Deutscher, G. Granular superconductors for
high kinetic inductance and low loss quantum devices. \emph{Appl. Phys. Lett.}
\textbf{117}, 062601 (2020).
\bibitem{deshpande} Deshpande, A. \emph{et al.} Tuning the superconducting dome in granular
aluminum thin films. \emph{J. Appl. Phys.} \textbf{137}, 013902 (2025).
\bibitem{winkel} Winkel, P. \emph{et al.} Anomalous frequency shift in low-loss
superconducting granular aluminum resonators. Preprint at
\url{https://arxiv.org/abs/2608.29282} (2026).
\bibitem{gao} Gao, J. \emph{et al.} Experimental evidence for a surface distribution of
two-level systems in superconducting lithographed microwave resonators. \emph{Appl. Phys.
Lett.} \textbf{92}, 152505 (2008).
\bibitem{probst} Probst, S., Song, F. B., Bushev, P. A., Ustinov, A. V. \& Weides, M.
Efficient and robust analysis of complex scattering data under noise in microwave
resonators. \emph{Rev. Sci. Instrum.} \textbf{86}, 024706 (2015).
\bibitem{clem} Clem, J. R. Inductances and attenuation constant for a thin-film
superconducting coplanar waveguide resonator. \emph{J. Appl. Phys.} \textbf{113}, 013910
(2013).
\bibitem{pearl} Pearl, J. Current distribution in superconducting films carrying quantized
fluxoids. \emph{Appl. Phys. Lett.} \textbf{5}, 65 (1964).
\bibitem{zmuidzinas} Zmuidzinas, J. Superconducting microresonators: physics and
applications. \emph{Annu. Rev. Condens. Matter Phys.} \textbf{3}, 169 (2012).
\end{thebibliography}

\begin{thebibliography}{9}\small
\bibitem{s-probst} Probst, S., Song, F. B., Bushev, P. A., Ustinov, A. V. \& Weides, M.
Efficient and robust analysis of complex scattering data under noise in microwave
resonators. \emph{Rev. Sci. Instrum.} \textbf{86}, 024706 (2015).
\bibitem{s-winkel} Winkel, P. \emph{et al.} Anomalous frequency shift in low-loss
superconducting granular aluminum resonators. Preprint at
\url{https://arxiv.org/abs/2608.29282} (2026).
\bibitem{s-mb} Mattis, D. C. \& Bardeen, J. Theory of the anomalous skin effect in normal and
superconducting metals. \emph{Phys. Rev.} \textbf{111}, 412 (1958).
\bibitem{s-zmuidzinas} Zmuidzinas, J. Superconducting microresonators: physics and
applications. \emph{Annu. Rev. Condens. Matter Phys.} \textbf{3}, 169 (2012).
\end{thebibliography}
\end{document}